\documentclass[aps,showpacs,twocolumn,prd,superscriptaddress,nofootinbib,floats,floatfix]{revtex4-1}

\usepackage[T1]{fontenc}
\usepackage[utf8]{inputenc}
\usepackage{graphicx}
\usepackage{xspace}
\usepackage{amsmath}
\usepackage{amsfonts}
\usepackage{amssymb}
\usepackage{latexsym}
\usepackage{microtype}
\usepackage{enumerate}
\usepackage{multirow}
\usepackage{tabularx}
\usepackage{lmodern}
\usepackage{verbatim}
\usepackage[dvipsnames,x11names,svgnames,rgb,table]{xcolor}
\usepackage[colorlinks]{hyperref}
\usepackage{orcidlink}
\usepackage{physics}
\usepackage{float}
\usepackage[table]{xcolor}
\usepackage{array}

\definecolor{lightblue}{RGB}{245,250,255}

\DeclareMathAlphabet{\mathpzc}{OT1}{pzc}{m}{it}

\definecolor{amethyst}{HTML}{a45ee5}
\definecolor{austriawien}{HTML}{441678}
\definecolor{dodgerblue}{HTML}{1E90FF}
\definecolor{wales}{HTML}{ff0038}

\definecolor{lightred}{RGB}{255,240,240}
\definecolor{lightgreen}{RGB}{235,248,235}
\definecolor{lightorange}{RGB}{255,244,225}

\definecolor{lightgrey}{gray}{0.88}
\definecolor{nocolor}{gray}{1}

\AtBeginDocument{
  \hypersetup{
    citecolor=dodgerblue,
    linkcolor=dodgerblue,   
    urlcolor=dodgerblue,
    filecolor=dodgerblue
    }
}

\newcommand{\bL}{\boldsymbol{\Lambda}}
\newcommand{\sa}{\sqrt{\alpha}}
\newcommand{\sai}{\sqrt{\alpha_i}}

\newcommand{\bham}{\affiliation{School of Physics and Astronomy, University of Birmingham, Edgbaston, Birmingham, B15 2TT, United Kingdom}}

\newcommand{\igwa}{\affiliation{Institute for Gravitational Wave Astronomy, University of Birmingham, Edgbaston, Birmingham, B15 2TT, United Kingdom}}

\begin{document}

\title{Constraining Einstein scalar Gauss Bonnet with Population Inference and Single Events}

\author{Shaun Swain \orcidlink{AAAA-BBBB-CCCC-DDDD}}
\email{sxs2159@student.bham.ac.uk}
\bham 
\igwa

\author{Geraint Pratten \orcidlink{0000-0003-4984-0775}}
\email{g.pratten@bham.ac.uk}
\bham 
\igwa

\hypersetup{pdfauthor={Swain et al.}}
\date{\today}

\begin{abstract}
Hierarchical inference is now a standard tool for agnostic population-level tests of General Relativity with binary black hole (BBH) mergers, but mapping agnostic constraints onto a specific theory often neglects correlations across post-Newtonian (PN) orders and source parameters.
Here, we perform a theory-specific hierarchical analysis of shift-symmetric Einstein-scalar-Gauss-Bonnet (EsGB) gravity using events from GWTC-4.0, systematically assessing how the key assumptions underpinning population-level bounds affect the constraints. 
Modeling the population distribution of the coupling as a truncated Gaussian, we obtain a 90\% upper bound on the posterior predictive distribution of $\sa \le 1.69\,\mathrm{km}$. 
This bound shifts by at most $0.46\,\mathrm{km}$ across alternative astrophysical and EsGB population models and event selections.
Neglecting astrophysical modeling and selection effects tightens the bound to $\sa \le 1.25$--$1.64\,\mathrm{km}$, while imposing a universal coupling \textit{a priori} gives direct bounds of $\sa \le 0.98$--$1.15\,\mathrm{km}$, depending on the event selection.
We find no evidence for a non-universal coupling. 
We also show that including GW190814, assuming it is a BBH, drives the population bound outside the weak-coupling regime.
Finally, we show that mapping agnostic single-order PN constraints onto EsGB can yield bounds that violate the weak-coupling condition, and that conclusions drawn from agnostic comparisons, such as those between GW250114 and the GWTC-4.0 population, do not necessarily carry over to a theory-specific analysis.
\end{abstract}

\maketitle

\section{Introduction}

Since the inaugural gravitational wave (GW) detection, GW150914 \cite{LIGOScientific:2016aoc}, Advanced LIGO \cite{LIGOScientific:2014pky} and Advanced Virgo \cite{VIRGO:2014yos} have confidently detected more than 300 gravitational wave signals from merging binary black holes~\cite{LIGOScientific:2018mvr, LIGOScientific:2020ibl, LIGOScientific:2021usb, KAGRA:2021vkt, LIGOScientific:2025slb, LIGOScientific:2026wfs}. 
Bayesian inference on individual signals allows us to both extract astrophysical parameters and also perform precision strong-field tests of General Relativity (GR)~\cite{LIGOScientific:2019fpa, LIGOScientific:2020tif, LIGOScientific:2021sio,LIGOScientific:2025wao,LIGOScientific:2026qni,LIGOScientific:2026fcf,LIGOScientific:2026wpt,LIGOScientific:2026oim,Julie:2024fwy}. A key limitation in testing beyond-GR theories is our comparatively poor understanding of the strong-field regime in the vast majority of proposed extensions. 
It is only in recent years that developments in numerical relativity have enabled the first systematic studies, for example see~\cite{Witek:2018dmd,Okounkova:2019zjf,Witek:2020uzz,Okounkova:2020rqw,East:2020hgw,Figueras:2021abd,Corman:2022xqg,AresteSalo:2023hcp,Nee:2024bur,AresteSalo:2025sxc,Lara:2026xcs}. 
However, these are often subject to additional limitations, such as being restricted to the weak-coupling regime or working in the decoupled limit~\cite{Ripley:2022cdh}. 

In a generic beyond-GR theory, the amplitude and phase of the gravitational waveform will necessarily differ from GR, leading to a characteristic dephasing of the signal. In Scalar-Tensor (ST) theories, such as Einstein-scalar-Gauss-Bonnet (EsGB), this dephasing is thought to arise due to the presence of an additional (scalar) radiation channel \cite{Yagi:2011xp, Lyu:2022gdr, Shiralilou:2020gah}, which leads to a faster loss of energy from the binary, together with conservative corrections to the orbital dynamics. 
Inspiral tests of GR attempt to model this dephasing using the parameterized post-Einsteinian (ppE) approach \cite{Yunes:2009ke}. Due to the large set of viable beyond GR theories, this approach is typically employed in the form of an agnostic null test. Here, terms in the post-Newtonian (PN) phase are deformed to allow for generic deviations from GR at each PN order, such that GR is recovered for vanishing deviations. Here, all PN orders should not be varied simultaneously as the recovered beyond GR parameters are typically unphysical. Instead, several Bayesian runs are performed, with a single PN order varied and the rest set to zero (e.g. see \cite{Agathos:2013upa,Meidam:2017dgf,Roy:2025gzv,Mehta:2022pcn,LIGOScientific:2026fcf}). In principle, such agnostic parameters can be mapped to specific theories, as was done in \cite{Sanger:2024axs, LIGOScientific:2026fcf, LIGOScientific:2026oim}, etc. While in some cases this procedure can provide meaningful constraints, it should not be expected to hold across all events. Agnostic tests do not encode any possible functional dependence of the deviation parameters on other intrinsic parameters, and cannot capture correlations across PN orders; in contrast, theory-specific tests handle this by construction, with the sacrifice that the results only apply to the theory in question. In the case of \cite{Sanger:2024axs}, the binary system GW230529\_181500 (hereafter GW230529) is composed of a low mass BH and a neutron star (NS); such objects have disparate sensitivities, a quantity that describes the adiabatic response of the object to the scalar field. As such, emission of dipole radiation is maximized, and a direct mapping of the leading order dipole term between the agnostic correction and that of EsGB gives a meaningful constraint. However, for other events, the points raised above become relevant as will be discussed below.

With a rapidly growing catalog of GW events, one can start making statements regarding the underlying binary black hole (BBH) population, using hierarchical inference. 
For example, using the GWTC-5 catalog one can begin to resolve interesting features of the mass distribution, infer correlations between effective spin, mass ratio and redshift, etc. Therefore, it is plausible that one can examine beyond GR effects in the same way. 
To date, hierarchical tests of GR have largely involved agnostic parameters, e.g. \cite{LIGOScientific:2026fcf, Isi:2019asy, LIGOScientific:2026oim} (See \cite{Payne:2023kwj} for a theory-specific hierarchical analysis on the graviton mass). 
Here, PN deviations of individual events are assumed to have been sampled from an underlying distribution, whose ansatz is typically chosen to be a Gaussian. Posterior distributions on the mean, $\mu_i$ and standard deviation $\sigma_i$ are determined for each PN deviation parameter, providing a clean null-test of GR ($\mu_i = \sigma_i = 0 \;\;\forall i$ recovers GR). 
Once again, correlations across PN orders and with intrinsic parameters are lost. 

Here, we explore various methods of constraining shift-symmetric EsGB with events from GWTC-4.0 \cite{LIGOScientific:2025slb}, which were available at the time. 
In this theory, all PN corrections are governed by a single beyond GR parameter, the EsGB coupling constant, $\sa$. 
Using the EsGB corrections to the waveform phase up to 2PN~\cite{Lyu:2022gdr}, noting that the 2PN term is only partially known, we obtain posterior distributions on $\sa$ for a subset of events from the O1-O4a observing runs. 
Because a single parameter governs every PN order, these posteriors naturally capture the correlations between PN orders and with the intrinsic parameters of the source.
In particular, we use hierarchical inference, using both astrophysically informed and agnostic hyper-likelihoods, to obtain upper bounds on the theory, incorporating selection effects where appropriate. In this approach, we assume that the $\sa$ distribution follows that of a truncated Gaussian, allowing data to inform the GR or EsGB hypotheses nested within this model. Additionally, we consider analyses in which it is \textit{a-priori} asserted that $\sa$ is a universal constant, allowing a posterior on $\sa$ to be calculated directly from a hierarchical approach or by multiplication of single-event likelihoods \cite{Zimmerman:2019wzo}. With these results to hand, we demonstrate that in general, conclusions drawn from comparisons between agnostic constraints on individual events and the population are not consistent with those drawn from a full EsGB analysis. Additionally, we show that PN constraints at various order from individual events do not generally obey the weak-coupling limit, and that a consistent use of higher PN orders in EsGB rectifies this issue.

The paper is organized as follows: in Sec.~\ref{sec:einstein_scalar_gauss_bonnet}, we motivate EsGB as a viable alternative theory of gravity, and provide a re-cap of how the frequency-domain waveform phase is modified due to EsGB corrections. In Sec.~\ref{sec:event_selection}, we outline the selection criteria used in this work, and provide the list of events incorporated within each population analysis. Additionally, we report an upper bound on $\sa$ and the weak-coupling parameter for each event, highlighting those that violate the latter. In Sec.~\ref{sec:likelihood_construction}, we discuss the various ways in which one can build hyper-likelihoods and population models for our analyses, demonstrating how to naturally incorporate information from astrophysical parameters and account for the relevant selection effects. In Sec.~\ref{sec:results}, we present the population-informed constraints on $\sa$, and analyze the robustness of these results to model choices and event selection. In Sec.~\ref{sec:comparison_to_constraints_of_gw250114}, we turn our attention to the agnostic PN constraints obtained from GWTC-4.0 and GW250114, discussing how mapping these constraints onto EsGB can lead to alternative conclusions with respect to a robust theory-specific analysis. 

Throughout the paper, we will use the term ``astrophysical`` to reference source properties that are unique to each event (i.e. masses, spins, redshift, etc.). This does not include $\alpha$, which is constant across all events. We use geometric units, where $G = c = 1$, unless specified.

\section{Einstein scalar Gauss-Bonnet} \label{sec:einstein_scalar_gauss_bonnet}

\subsection{Motivation}
\label{subsec:einstein_scalar_gauss_bonnet_motivation}

EsGB is a natural candidate to explore as an alternative theory of gravitation. The EsGB action in the Einstein-frame is given by
\begin{equation} \label{eq:EsGB_action}
    S = \int \mathrm{d^4}x \sqrt{-g}\bigg(\frac{R}{16\pi} - \frac{1}{2}\nabla_\mu\phi \nabla^\mu\phi  - V(\phi) + \alpha f(\phi)\mathcal{R}^2_\mathrm{GB} \bigg)
\end{equation}
where $R$ is the Ricci scalar, $g$ is the determinant of the metric tensor, $\phi$ is a scalar field, $\alpha$ is the Gauss-Bonnet coupling constant and 
\begin{equation} \label{eq:gauss_bonnet_term}
    \mathcal{R}^2_\mathrm{GB} = R_{\mu\nu\rho\sigma}R^{\mu\nu\rho\sigma} - 4R_{\mu\nu}R^{\mu\nu} + R^2
\end{equation}
is the Gauss-Bonnet invariant. We choose a vanishing scalar field potential, $V(\phi) = 0$, such that our scalar field is massless. 

EsGB can be motivated in two distinct but complementary ways. The top-down viewpoint is that the Gauss Bonnet term emerges from the dimensional reduction of heterotic string theories \cite{Zwiebach:1985uq, Gross:1986mw, Metsaev:1987zx}. The bottom-up perspective is that EsGB can be considered as an effective field theory (EFT) extension of GR, where one truncates a systematic derivative expansion of some UV complete theory. In particular, the EsGB action contains a $4\partial$ term coupled to a scalar field via the EsGB coupling constant, $\alpha$. Note, $\alpha$ carries dimensions of length squared, i.e. $[\alpha] = L^2$. To date, GR has demonstrated remarkable consistency with observations \cite{Will:2014kxa,LIGOScientific:2019fpa, LIGOScientific:2020tif, LIGOScientific:2021sio}. It is therefore imperative that any viable alternative theory of gravity exhibits minor deviations from GR. More precisely, we assume that the $4\partial$ component of Eq.~\ref{eq:EsGB_action} is small compared to the original Einstein-Hilbert term, leading to a weak coupling condition $\sa \lesssim \ell$ where $\ell$ is some characteristic scale of the system. As in \cite{Lyu:2022gdr}, we approximate the weak-coupling condition as 
\begin{align}\label{eq:weak_coupling_condition}
    \zeta \sim 16\pi \alpha^2/m_2^4 \le  0.5,
\end{align} 
where we have taken the length scale to be the smallest mass of the system. In this weakly-coupled regime, EsGB admits strongly hyperbolic, well-posed systems of equations \cite{Kovacs:2020ywu, Kovacs:2020pns, East:2020hgw, AresteSalo:2023mmd, AresteSalo:2022hua, Shum:2025lgp}. 
This result has led to the possibility of performing numerical relativity simulations of compact binaries in EsGB \cite{East:2020hgw, East:2022rqi, Corman:2022xqg, AresteSalo:2022hua, AresteSalo:2023mmd, AresteSalo:2023hcp, Corman:2024vlk, AresteSalo:2025sxc, Corman:2025wun, AresteSalo:2026zzc, Swain:2026dfr, Lara:2026xcs}.

Restricting ourselves to small values of $\phi$ (a valid approximation in the weak-coupling regime), we can Taylor expand $f(\phi)$ around the origin.  
The first term in this expansion is a constant and does not contribute to the equations of motion. This is because the resulting term in the action is a topological invariant, and therefore only contributes to the action as a constant. As such, Eq. \ref{eq:EsGB_action} becomes
\begin{equation} \label{eq:EsGB_action_ss}
    S = \int \mathrm{d^4}x \sqrt{-g}\bigg(\frac{R}{16\pi} - \frac{1}{2}\nabla_\mu\phi \nabla^\mu\phi + \alpha \phi\mathcal{R}^2_\mathrm{GB} \bigg)
\end{equation}
where terms of $\mathcal{O}(\phi^2)$ are ignored. This is known as shift-symmetric EsGB as shifting $\phi \rightarrow\phi + \phi_0$, where $\phi_0$ is a constant, leaves the equations of motion invariant. Importantly, this action belongs to the family of ST theories known as Horndeski gravity \cite{Horndeski:1974wa}. Such theories are of significant interest, as they possess second order equations of motion in four dimensions, thus avoiding Ostrogradsky instabilities \cite{Ostrogradsky:1850fid}. 

To date, the most stringent upper bound (using gravitational wave observations) on $\alpha$ is $\sa\le 0.28 \; \mathrm{km}$ from GW230529, obtained using the flexible theory independent (FTI) framework \cite{Sanger:2024axs, Mehta:2022pcn}, with other bounds of $\sa \le  1.18 \; \mathrm{km}$ \cite{Lyu:2022gdr} and $\sa \le 1.7 \;\mathrm{km}$ \cite{Perkins:2021mhb}, coming from multi-event analyses. Note, the bound from \cite{Lyu:2022gdr} is subject to the ambiguous nature of the source classification. 

\subsection{Parameterized Corrections to the Waveform Phase in EsGB}\label{sec:corrections_to_waveform_phase}

In the stationary phase approximation (SPA), the frequency domain waveform in GR is given by \cite{Cutler:1994ys, Thorne:1987}
\begin{align}
    h_\mathrm{GR}(f) = A(f)e^{i\Psi^\mathrm{GR}(f)}
\end{align}
where $f$ here is defined as the GW frequency.
Following \cite{Lyu:2022gdr, Sanger:2024axs}, the spherical harmonic modes of the GR waveform phase have the structure
\begin{align}
    \Psi_{\ell m}^\mathrm{GR}(f) = 2\pi f t_c - \varphi_c - \frac{\pi}{4} + \varphi_{\ell m}^\mathrm{GR}(f)
\end{align}
where $\varphi_{\ell m}^\mathrm{GR}(f)$ is the ($\ell, m$) mode of the TaylorF2 phase, while $t_c$ and $\varphi_c$ are the time and phase at coalescence, respectively. More explicitly, the TaylorF2 phase is given by
\begin{align} \label{eq:tf2_phase}
    \varphi^\mathrm{GR}_{\ell m}(f) = \frac{3}{128\eta v^5
    }\frac{m}{2}\sum_{n=0}^7 [\psi_n^\mathrm{GR} + \psi_{n(l)}^\mathrm{GR} \log(v)]v^{n}.
\end{align}
where $v = (2 \pi f M/m)^{1/3}$ is the the binary velocity, $M = m_1+m_2$ is the total mass and $m$ is the azimuthal number. In Eq.~\ref{eq:tf2_phase}, $v$ serves as the expansion parameter, with $n/2$ counting the PN order\footnote{The subscript $l$ in $\psi_{n(l)}^\mathrm{GR}$ implies that it is a logarithmic term. It is not related to the orbital angular momentum number $\ell$.}. The functions $\psi_n^\mathrm{GR}$ and $\psi_{n(l)}^\mathrm{GR}$ depend on the binary's intrinsic parameters in a non-trivial manner and can be found in \cite{Blanchet:2013haa}. 
The EsGB corrections also introduce a terms at $-1$PN and $0.5$PN order, corresponding to $n = -2$ and $n = 1$, respectively, which are absent in GR.

We include beyond GR corrections to the TaylorF2 phase as absolute deviations, taking 
\begin{align} \label{eq:tiger_deviations}
    \psi_n^\mathrm{GR} \rightarrow \psi_n^\mathrm{GR} + \delta\psi_n^\mathrm{EsGB}.
\end{align}
The EsGB corrections have been calculated up to 1.5PN, with partial information available at 2PN \cite{Lyu:2022gdr, Sanger:2024axs, Julie:2019sab, Shiralilou:2020gah, Shiralilou:2021mfl, Julie:2022huo, Bernard:2022noq, Julie:2022qux}. Unless specified, we implement corrections up to 2PN order in our analyses. From the EsGB action (Eq.~\ref{eq:EsGB_action_ss}), one finds $\delta \psi_n^\mathrm{EsGB}$ takes the form
\begin{align} \label{eq:functional_form_of_deviations}
    \delta \psi_n^\mathrm{EsGB} = \frac{\alpha^2}{M^4}c_n 
\end{align}
where the coefficients $c_n$ can be found in \cite{Lyu:2022gdr}. Inspection of the $c_n$ coefficients shows a non-trivial dependence of each PN correction on the intrinsic parameters, $m_i$ and $s_i$, where
\begin{align}
    s_i = 2\frac{\sqrt{1-\chi_i^2} - 1 + \chi_i^2}{\chi_i^2} \;\;\;, \;\;\; i \in \{1,2\}
\end{align}
is a spin-induced correction to the scalar charge of black hole $i$ that depends on the dimensionless spin parameter, $\chi_i$ \cite{Yagi:2011xp}. 
This spin dependent factor alters the so-called black hole sensitivities, affecting the response of the black holes to the excited scalar field \cite{Julie:2019sab, Julie:2022huo}. 
The -$1$PN and $0.5$PN corrections only depend quadratically on the combination $\sim m_1^2s_2 - m_2^2s_1$. 
Systems with asymmetric masses or spins can maximize this quantity, leading to tighter constraints on $\sa$. 
Likewise, because every PN coefficient shares a common factor of $\alpha^2/M^4$, lower-mass systems will accumulate a larger dephasing relative to GR, and also have more cycles in the sensitive band. 
As such, we would typically expect the best constraints to come from low-mass systems. 

Note that the complete 1.5PN term was calculated in \cite{Sanger:2024axs} for fractional deviations. Here, we translate this to an absolute deviation, thus completing the missing part of the 1.5PN coefficient in \cite{Lyu:2022gdr}. 
The full PN expressions used in this work can be found in App.~\ref{app:esgb_post_newtonian_waveform_corrections}. 
These expressions are, by construction, written in terms of source-frame quantities. 
However, as we sample directly in detector-frame quantities, we actually infer a redshifted EsGB coupling. 
Specifically, Eq.~\ref{eq:functional_form_of_deviations} can be expressed as 
\begin{align}
    \delta \psi_n^\mathrm{EsGB} = \frac{\alpha_\mathrm{det}^2}{M_\mathrm{det}^4}c_n = \frac{\alpha_\mathrm{det}^2}{M_\mathrm{src}^4 (1+z)^4}c_n = \frac{\alpha_\mathrm{src}^2}{M_\mathrm{src}^4}c_n
\end{align}
where $\alpha_\mathrm{src} = \alpha_\mathrm{det}/(1+z)^2$. 
However, we note that a prior that is uniform in $\sqrt{\alpha_{\rm det}}$ over $[0,A]$ would induce a prior of the form $ \pi(\sqrt{\alpha_{\rm src}}) = (1+z)/A$ on $[0,A/(1+z)]$. 
As such, we correct for this in post-processing by reweighting each sample by the appropriate importance weight. 
Throughout the paper, it is implied that any results quoted in terms of $\sa$ refer to the source-frame coupling constant. 

\section{Event Selection}
\label{sec:event_selection}

The primary component to our various population analyses is a set of posterior samples from each event that meets a chosen selection criteria. Here, we outline this criteria used in this work, the subsequent events and details of their analysis. 

\begin{table*}[ht]
    \centering
    \caption{Summary of all events that meet our selection criteria for O1, O2, O3 and O4a. We show the 90\% one-sided upper bound on $\sa$ and on $\zeta$ for each event. The left-hand columns list the O1, O2, O3a, and O3b events respectively. The right-hand columns list the O4a events. An asterisk denotes an event that is not included in the analyses unless otherwise specified, while boldface values in the $\zeta$ column denote those that violate the weak-coupling condition of Eq.~\ref{eq:weak_coupling_condition}.}
    \label{tab:events_and_constraints}
    \setlength{\tabcolsep}{0.0cm}
    \renewcommand{\arraystretch}{1}

    \newcommand{\rowtop}{\rule{0pt}{2.8ex}}
    \newcommand{\rowbot}{\rule[-1.2ex]{0pt}{0pt}}
    \newcommand{\groupline}{\noalign{\global\advance\rownum by -1\relax}\cline{1-3}\noalign{\vskip\arrayrulewidth}}

    \rowcolors{2}{white}{lightblue}

    \begin{tabular}{
    @{}
    >{\minipage[c]{0.19\textwidth}\raggedright\arraybackslash\rowtop}
    l
    <{\unskip\rowbot\endminipage}
    >{\minipage[c]{0.155\textwidth}\centering\arraybackslash\rowtop}
    l
    <{\unskip\rowbot\endminipage}
    >{\minipage[c]{0.155\textwidth}\centering\arraybackslash\rowtop}
    l
    <{\unskip\rowbot\endminipage}
    >{\minipage[c]{0.19\textwidth}\raggedright\arraybackslash\rowtop}
    l
    <{\unskip\rowbot\endminipage}
    >{\minipage[c]{0.155\textwidth}\centering\arraybackslash\rowtop}
    l
    <{\unskip\rowbot\endminipage}
    >{\minipage[c]{0.155\textwidth}\centering\arraybackslash\rowtop}
    l
    <{\unskip\rowbot\endminipage}
    @{}
    }
        \hline\hline

        \rowcolor{white}
        \textbf{Event} & $\sa$ [km] & $\zeta$ & \textbf{Event} & $\sa$ [km] & $\zeta$ \\
        \hline\hline

        GW150914 & 11.44 & 0.270 & GW230605\_065343 & 3.97 & 0.174 \\
        GW151226 & 2.44 & 0.081 & GW230624\_113103 & 9.86 & $\mathbf{1.230}$ \\
        \groupline
        GW170104 & 7.48 & 0.206 & GW230627\_015337 & 1.11 & 0.011 \\
        GW170608 & 2.08 & 0.052 & GW230628\_231200 & 15.19 & $\mathbf{0.878}$ \\
        GW170814 & 11.30 & $\mathbf{0.685}$ & GW230630\_234532 & 1.96 & 0.070 \\
        \groupline
        GW190408\_181802 & 7.07 & 0.298 & GW230702\_185453 & 23.87 & $\mathbf{7.573}$ \\
        GW190412 & 2.78 & 0.150 & GW230731\_215307 & 2.25 & 0.071 \\
        GW190512\_180714 & 4.09 & 0.150 & GW230811\_032116 & 9.97 & 0.400 \\
        GW190521\_074359 & 18.37 & $\mathbf{1.048}$ & GW230904\_051013 & 2.07 & 0.080 \\
        GW190630\_185205 & 9.73 & 0.306 & GW230919\_215712 & 7.69 & 0.221 \\
        GW190707\_093326 & 2.51 & 0.101 & GW230924\_124453 & 9.50 & 0.352 \\
        GW190708\_232457 & 3.94 & 0.110 & GW230927\_153832 & 4.81 & 0.080 \\
        GW190720\_000836 & 2.67 & 0.118 & GW231020\_142947 & 2.58 & 0.133 \\
        GW190728\_064510 & 2.63 & 0.126 & GW231104\_133418 & 2.95 & 0.143 \\
        GW190814\textsuperscript{*} & 0.64 & 0.047 & GW231108\_125142 & 6.94 & 0.298 \\
        GW190828\_063405 & 15.45 & $\mathbf{1.411}$ & GW231110\_040320 & 4.37 & 0.155 \\
        GW190828\_065509 & 3.90 & 0.329 & GW231113\_200417 & 2.49 & 0.132 \\
        GW190924\_021846 & 1.42 & 0.052 & GW231114\_043211 & 2.80 & 0.205 \\
        \groupline
        GW191129\_134029 & 1.97 & 0.077 & GW231118\_005626 & 7.45 & $\mathbf{1.469}$ \\
        GW191204\_171526 & 2.05 & 0.040 & GW231118\_090602 & 2.08 & 0.052 \\
        GW191215\_223052 & 7.15 & 0.354 & GW231206\_233901 & 27.07 & $\mathbf{5.178}$ \\
        GW191216\_213338 & 2.05 & 0.058 & GW231224\_024321 & 2.08 & 0.075 \\
        GW200129\_065458 & 10.07 & 0.276 & GW231226\_101520 & 14.90 & 0.443 \\
        GW200202\_154313 & 2.13 & 0.084 & -- & -- & -- \\
        GW200225\_060421 & 6.10 & 0.466 & -- & -- & -- \\
        GW200311\_115853 & 11.07 & 0.321 & -- & -- & -- \\
        GW200316\_215756 & 2.66 & 0.138 & -- & -- & -- \\
        
        \hline\hline
    \end{tabular}
\end{table*}

We perform Bayesian inference on a subset of events from GWTC-4.0 \cite{LIGOScientific:2025slb}. Specifically, we analyze two-detector BBH events that have a false alarm rate, FAR $\le 10^{-3}\;yr^{-1}$, and an inspiral SNR, $\rho_\mathrm{insp} > 6$, as in \cite{LIGOScientific:2026fcf}. The events of GWTC-4.0 that meet this criteria are shown in Tab.~\ref{tab:events_and_constraints}, together with an upper bound on $\sa$ (determined as the one-sided 90\% credible interval (C.I.) of the 1D marginal of $\sa$) and a corresponding value of the weak-coupling parameter. To calculate the weak-coupling parameter for single events, we compute $\zeta$ using all $\sa$ and $m_2$ samples and quote the 90\% C.I. on this distribution; this naturally includes the uncertainty of both parameters in our estimate for $\zeta$ \footnote{This is different to the calculation in \cite{Perkins:2021mhb}, which combines the 90\% C.I. on $\sa$ with the median value of $m_2$ to obtain an approximate value of $\zeta$. We have checked that our conclusions remain the same using this method.}. 

Due to the ambiguous nature of the secondary compact object, we omit GW190814\_211039 (hereafter GW190814) \cite{LIGOScientific:2020zkf} from our hierarchical analyses unless otherwise stated; however, we include this event in Tab.~\ref{tab:events_and_constraints} for completeness. 
The resulting dataset constitutes 21 events from O3 (excluding GW190814), 23 from O4a, and 5 events from O1-O2. 
As such, we have 44 events in the joint O3 \& O4a analyses, and 49 in the O1-O4a analyses. 
Of these binaries, 8 events (7 in O3 and O4a) violate the weak-coupling condition at 90\% credibility.

\section{Likelihood Construction} \label{sec:likelihood_construction}
Here we outline several approaches to performing tests of GR with a population of compact binaries.
These differ in how the likelihood is constructed, in the role played by astrophysical population models, and in the treatment of selection effects.
Shift-symmetric EsGB has a single parameter, $\alpha$, common to all events. 
Whilst this can be used to simplify the likelihood~\cite{Zimmerman:2019wzo}, we do not impose it \textit{a priori} in all cases.

The first class of analyses, denoted \textit{astrophysically informed}, considers the complete hierarchical analysis following~\cite{Loredo:2004nn,Farr:2015fgmc,Mandel:2018mve,Vitale:2020aaz}, in which the likelihood explicitly accounts for the relevant selection effects and astrophysical population modeling. 
The importance of this joint modeling was highlighted in~\cite{Payne:2023kwj}, who demonstrated that fixing the astrophysical population distribution can bias the inferred beyond GR hyperparameters, potentially leading to false deviations from GR. 
Here, we explore a few aspects to the full hierarchical problem. 
First, we consider a range of astrophysical population models to gauge how astrophysical modeling propagates into inferences on the beyond GR parameters.  
Second, we explore more flexible models for the population distribution of $\sa$, and demonstrate how we can perform a consistency check on the assumption of a single shared parameter. 
This includes analyses that account for a bimodal population of binaries consisting of non-scalarised and dynamically scalarised binaries, as could be the case in more general theories beyond the shift-symmetric model considered here. Finally, we reduce the flexibility of the $\sa$ model, by assuming a common-coupling across all events, and consider the distribution on $\sa$ to be a delta function, as is expected from both GR and shift-symmetric EsGB.

We refer to the second class of analyses as \textit{astrophysically agnostic}, as no population model is imposed on the astrophysical parameters beyond the priors adopted for the individual-event analyses. 
However, as noted in Ref.~\cite{Payne:2023kwj}, the choice of PE priors will still play a role as the beyond GR parameters will often be correlated with the astrophysical parameters at the event level. 
For example, $\sa$ depends on the masses and spins through the spin-dependent scalar charges~\cite{Yagi:2011xp} and corrections to the PN coefficients~\cite{Lyu:2022gdr}. 
Within this class, we consider two approaches to deriving population-level constraints on $\sa$. 
The first follows the hierarchical framework of~\cite{Isi:2019asy}, in which the per-event couplings are treated as draws from a common distribution whose parameters are inferred from the data. 
The second is the common-coupling approach of~\cite{Zimmerman:2019wzo}, in which all events are assumed \textit{a priori} to share the same value of $\sa$, allowing us to multiply the marginal likelihoods of the individual events. This differs from the other ``common-coupling'' construction above by the lack of direct astrophysical modeling.

These four constructions can be nested given the right limits, approximations, and assumptions. 
The astrophysically agnostic approach can be obtained from the astrophysically informed one by fixing the astrophysical hyperparameters, meaning that the selection function becomes a constant. 
This is exact only if the astrophysical distribution coincides with the priors used in the individual event analyses, and the selection function is independent of the EsGB hyperparameters.
Here, our priors differ from event-to-event and are uniform in detector frame masses, not source-frame. 
The common-coupling analysis is in turn the limit that the population width goes to zero, i.e. $\sigma \rightarrow 0$. 
Differences between the astrophysically informed and astrophysically agnostic results help quantify the impact of the astrophysical distribution on our constraints of beyond GR parameters~\cite{Payne:2023kwj}.

To perform our analyses, we make use of the open source \texttt{GWPopulation} package \cite{Talbot2025, 2019PhRvD.100d3030T}, a population inference code built on the existing $\texttt{bilby}$ infrastructure \cite{bilby_paper, bilby_doi, bilby_pipe_paper} that utilizes GPU architectures to accelerate parallel computations using \texttt{JAX} \cite{jax2018github} and \texttt{cupy} \cite{cupy_learningsys2017}. We also utilize the probabilistic programming language, \texttt{Stan} \cite{carpenter2017stan}.

\subsection{Joint Astrophysical \& EsGB Likelihood}
\label{sec:joint_astrophysical_and_esgb_likelihood}
Given a catalog of GW data, $\{\boldsymbol{d}_i\}$, the general goal of hierarchical Bayesian inference is to infer the posteriors $p(\boldsymbol{\Lambda}|\boldsymbol{d}_i)$ for the parameters $\boldsymbol{\Lambda}$ that characterize some underlying population model. 
In the context of hierarchical Bayesian inference, the parameters $\boldsymbol{\Lambda}$ are referred to as hyperparameters. 
Following Bayes' theorem, we have
\begin{equation}
    p(\boldsymbol{\Lambda} \vert \{ \boldsymbol{d}_i\}) = \frac{\mathcal{L}(\{\boldsymbol{d}_i\}\vert\boldsymbol{\Lambda})\pi(\boldsymbol{\Lambda})}{\mathcal{Z}(\{\boldsymbol{d}_i\})},
\end{equation}
where $\pi(\boldsymbol{\Lambda})$ denotes the hyperpriors on the population hyperparameters, $\mathcal{L}(\{\boldsymbol{d}_i\}\vert\boldsymbol{\Lambda})$ the hyperlikelihood, and $\mathcal{Z}(\{\boldsymbol{d}_i\})$ is the marginalized hyperlikelihood or hyperevidence. 

Assuming that the merger rate of compact binaries can be modeled as an inhomogeneous Poisson process, the hyperlikelihood can be written as~\cite{Loredo:2004nn,Farr:2015fgmc,Mandel:2018mve,Vitale:2020aaz}
\begin{align}
\mathcal{L}(\lbrace \boldsymbol{d}_i \rbrace, N_{\rm obs} | \boldsymbol{\Lambda}) &= e^{-N_{\rm exp} (\boldsymbol{\Lambda})} N(\boldsymbol{\Lambda})^{N_{\rm obs}} \, \\
\nonumber &\qquad \times \prod^{N_{\rm obs}}_{i=1} \displaystyle\int d \boldsymbol{\theta}_i \, \mathcal{L}(\boldsymbol{d}_i | \boldsymbol{\theta}_i) \, \pi(\boldsymbol{\theta}_i | \boldsymbol{\Lambda}),
\end{align}
Here, $N$ is the expected total number of mergers in the observing period, both detected and non-detected, $N_{\rm obs}$ is the number of observed events that meet our selection criteria, and $\xi(\boldsymbol{\Lambda})$ is the fraction of the population characeterized by $\boldsymbol{\Lambda}$ that would be observed according to our selection criteria. 
The expected number of detections is therefore $N_{\rm exp} = N\,\xi(\boldsymbol{\Lambda})$.
Assuming a scale-invariant rate prior $\pi(N) \propto 1 / N$, we can marginalize over $N$ to find the rate-marginalized hierarchical likelihood~\cite{Fishbach:2018edt,Mandel:2018mve,Essick:2023upv} 
\begin{equation}\label{eq:hyperlikelihood}
    \mathcal{L}(\{\boldsymbol{d}_i\}\vert\boldsymbol{\Lambda}) \propto \prod^{N_\mathrm{obs}}_{i=1}\frac{\int \mathrm{d} \boldsymbol{\theta}_i \mathcal{L}(\boldsymbol{d}_i\vert\theta_i)\pi(\boldsymbol{\theta}_i\vert\boldsymbol{\Lambda})}{\xi(\boldsymbol{\Lambda})}.
\end{equation}
The set of hyperparameters considered here can be written as $\boldsymbol{\Lambda}=
\{\boldsymbol{\Lambda}_\mathrm{astro}, \boldsymbol{\Lambda}_\mathrm{EsGB} \}$, where $\boldsymbol{\Lambda}_\mathrm{astro}$ governs the hyperparameters of the mass, spin and redshift distributions, while $\boldsymbol{\Lambda}_\mathrm{EsGB}$ governs the hyperparameters of a particular model for $\alpha$ (see Sec.~\ref{sec:population_models} for details). 
The selection effects that enter the denominator of Eq.~\ref{eq:hyperlikelihood} can be calculated following~\cite{Essick:2025zed},
\begin{equation}\label{eq:selection_function}
    \xi(\boldsymbol{\Lambda}) = \int_{\mathcal{M}^{\boldsymbol{d}}} \mathrm{d} \boldsymbol{d} \int \mathrm{d}\boldsymbol{\theta} \mathcal{L}(\boldsymbol{d}\vert \boldsymbol{\theta})\pi(\boldsymbol{\theta}\vert\boldsymbol{\Lambda}),
\end{equation}
and allows us to account for the Malmquist bias in gravitational wave surveys~\cite{Loredo:2004nn,Mandel:2018mve}. 
The integral over all data realizations is performed for data sets that meet our selection criteria, i.e. those belonging to the set
\begin{equation}
    \mathcal{M}^{\boldsymbol{d}} = \{\boldsymbol{d} \; | \; \rho_\mathrm{insp} > 6, \mathrm{FAR} \le 10^{-3} \mathrm{yr}^{-1}\}.
\end{equation}
The choice of selection criteria impacts the calculation of the selection effects $\xi(\boldsymbol{\Lambda})$ and hence $N_{\rm exp} (\boldsymbol{\Lambda})$. 

The task of population inference now reduces to computing these two integrals. 
Using importance sampling, the numerator of Eq.~\ref{eq:hyperlikelihood} can be approximated by
\begin{equation} \label{eq:monte_carlo_likelihood}
    \int \mathrm{d}\boldsymbol{\theta}_i \mathcal{L}(\boldsymbol{d}_i\vert \boldsymbol{\theta}_i)\pi(\boldsymbol{\theta}_i\vert\boldsymbol{\Lambda}) \approx \frac{1}{N_s^i} \sum_{j=1}^{N_s^i} \mathcal{Z}(\boldsymbol{d}_i) \frac{\pi(\boldsymbol{\theta}_i^j \vert \boldsymbol{\Lambda})}{\pi(\boldsymbol{\theta}_i^j)}
\end{equation}
where $N_s^i$ is the number of posterior samples obtained for event $i$, $\boldsymbol{\theta}^j_i$ the $j$-th sample, $\pi(\boldsymbol{\theta}^j_i)$ is the prior used in the individual-event analysis, and $\mathcal{Z}(\boldsymbol{d}_i)$ the individual-event evidence. 
In the case of Eq. \ref{eq:selection_function}, the selection function is estimated via an injection campaign. 
Here, a large set of event parameters are sampled from some suitably chosen injection population distribution, $\pi(\boldsymbol{\theta}_i \vert \boldsymbol{\Lambda}_\mathrm{inj})$. 
This injection population can then be passed to the detection pipelines to provide a representative estimate of the sensitivity of the detector network~\cite{Essick:2025zed}.  
This allows us to approximate the selection function as 
\begin{equation}
    \xi(\boldsymbol{\Lambda}) \approx \frac{1}{N_\mathrm{inj}} \sum_{i=1}^{N_\mathrm{rec}} \frac{\pi(\boldsymbol{\theta}_i\vert\boldsymbol{\Lambda})}{\pi(\boldsymbol{\theta}_i \vert \boldsymbol{\Lambda}_\mathrm{inj})}
\end{equation}
where $N_\mathrm{inj}$ and $N_\mathrm{rec}$ are the total number of injections and the number of recovered injections, respectively. 
Therefore, $\xi(\boldsymbol{\Lambda})$ is interpreted as the fraction of events that are ``visible'' to the detector network for a given set of distribution parameters.

From an EFT perspective, GW signal morphology in EsGB is expected to be very close to predictions of GR. Indeed, many numerical relativity simulations demonstrate that the amplitude and phase difference of GW signals between EsGB and GR are small (see e.g. \cite{East:2022rqi, Corman:2022xqg, Corman:2024vlk, AresteSalo:2025sxc, Corman:2025wun}), at least to the order of the current tightest constraints on $\alpha$ \cite{Sanger:2024axs}. Therefore, the impact of a non-zero $\alpha$ on the sensitivity estimates should be negligible \cite{Magee:2023muf} and we proceed by using the results of the O3 and O4a injection campaigns \cite{Essick:2025zed} to estimate the selection function as 
\begin{equation} \label{eq:selection_function_approx}
    \xi(\boldsymbol{\Lambda}) \approx \xi(\boldsymbol{\Lambda}_\mathrm{astro}).
\end{equation}
Such injection campaigns only record the FAR and total SNR of the signals, allowing one to compute an estimated sensitivity volume based on these respective thresholds. However, since we impose the additional selection criterion of $\rho_\mathrm{insp} > 6$, we must incorporate this into our selection effects. Following \cite{Payne:2023kwj}, we compute $\rho_\mathrm{insp}$ for all events in O3 and O4a, that satisfy $\mathrm{FAR} < 10^{-3} \mathrm{yr}^{-1}$ \cite{LIGOScientific:2020tif,LIGOScientific:2021sio,LIGOScientific:2026fcf}, and construct a linear fit of $\rho_\mathrm{insp}$ as a function of the source-frame total mass. Due to the  sensitivity difference of the interferometer networks during O3 and O4a, we perform separate fits for O3 and O4a and determine the sensitivity volume for both observing periods. 

An additional concern is the following: we find several of the events in Tab.~\ref{tab:events_and_constraints} have 90\% upper bounds above the weak-coupling limit and one may be tempted to leave these events out of the analysis. However, this requires a modification of our selection effects via an additional campaign which is beyond the scope of this work. Therefore, we do not omit these events and simply require that the constraints obtained from the hierarchical analysis obey the weak-coupling condition.

\subsection{Population Models} \label{sec:population_models}
For the astrophysical distributions, we choose the following parametric models from the GWTC-4.0 population study \cite{LIGOScientific:2025pvj}: \texttt{Broken Power Law + 2 Peaks}, \texttt{Gaussian Component Spins}  and \texttt{Power Law Redshift}. Unless specified, we use the same priors on the parameters of these models as in the appendix of \cite{LIGOScientific:2025pvj}.

For $\sa$, we follow the hierarchical approach of Refs.~\cite{Isi:2019asy,Payne:2023kwj}.
In shift-symmetric EsGB, $\sa$ is a universal constant, meaning that the true value of $\sa$ is the same for every event and the per-event posteriors should be identical up to measurement uncertainties.
Rather than imposing this \textit{a priori}, we instead take the per-event values of $\sa$ to be drawn from a common distribution. 
Since PN corrections depend on $\sa$ only through $\alpha^2$, we take $\sa \geq 0$ without loss of generality. 
Likewise, since the higher moments are not expected to be resolvable given the current number of observations, we can model this distribution as a truncated Gaussian with location $\mu_{\alpha}$ and scale $\sigma_{\alpha}$ truncated to $\sa \geq 0$.
This corresponds to the maximum-entropy choice for fixed first and second moments~\cite{Isi:2019asy}. 

Treating $\sa$ as a random variable with support on the interval $[0, \infty)$, the truncated Gaussian can be written as
\begin{align}
\label{eq:esgb_pop_model}
\mathcal{N}_\mathrm{T}(\sa \,\vert\, \mu_\alpha, \sigma_\alpha) =  \frac{\mathcal{N} \big( (\sa - \mu_\alpha) /{\sigma_\alpha} \big)}{\sigma_\alpha\; \Phi(\mu_\alpha / \sigma_\alpha)},
\end{align}
where 
\begin{align}
\mathcal{N}(z) &= e^{-z^2/2}/\sqrt{2\pi}, \\
    \Phi(z) &= \frac{1}{2}\left[1 + \mathrm{erf}\!\left(\frac{z}{\sqrt{2}}\right)\right]
\end{align}
are the standard normal probability density and cumulative distribution functions.  
We denote this as the \texttt{Truncated Gaussian} model. 
Unless otherwise specified, we adopt uniform hyperpriors $\mu_\alpha \sim \mathcal{U}(0, 5)\,\mathrm{km}$ and $\sigma_\alpha \sim \mathcal{U}(0.01, 5)\,\mathrm{km}$. 

This model nests a number of physical hypotheses of interest. 
First, GR corresponds to the limit $\mu_{\alpha} = \sigma_{\alpha} = 0$. 
Second, shift-symmetric EsGB corresponds to the limit $\sigma_{\alpha} = 0$ with $\mu_{\alpha} \neq 0$. 
In this limit, the population collapses to $\delta(\sa - \mu_{\alpha})$, so that each event integral in Eq.~\ref{eq:hyperlikelihood} reduces to the event likelihood evaluated at the common-coupling, marginalized over the binary parameters under the astrophysical population model.  
A non-zero $\sigma_{\alpha}$ is not a prediction of EsGB but does allow us to capture event-to-event scatter beyond measurement uncertainties. 
Such scatter could arise from unmodeled systematics in the waveform or population models, for example. 
The posterior on $\sigma_{\alpha}$ therefore provides a consistency check on the common-coupling hypothesis that is not available when we just multiply the likelihoods. 
Because of the truncation, $\mu_{\alpha}$ is the location of the parent Gaussian and not the mean of the per-event distribution. 
For $\mu_{\alpha} = 0$ and $\sigma_{\alpha} > 0$, the model is a half-normal distribution with mean $\sigma_{\alpha} \sqrt{2/\pi}$, so a bound on $\mu_{\alpha}$ only constrains the common-coupling in the limit $\sigma_{\alpha} \rightarrow 0$. 

The Monte Carlo weights that contribute to the likelihood (Eq.~\ref{eq:monte_carlo_likelihood}) for small $\sigma_\alpha$ are only non-zero for samples $\sa \sim \mu_\alpha$. 
As such, the effective sample size drastically reduces in this limit. 
To rectify this problem, we smooth the $\sa$ samples using Gaussian kernels, broadly following the prescription outlined in~\cite{Payne:2023kwj}. 
In doing so, convergence of the Monte Carlo integration significantly increases as many more samples in the neighborhood of $\mu_\alpha$ contribute to the likelihood. 
In Appendix~\ref{app:gaussian_kernel_smoothing_of_posterior_samples}, we demonstrate how the lack of convergence can bias our posteriors in this limit.

As a check on the robustness of our $\mu_\alpha$ and $\sigma_\alpha$ posterior distributions, we also consider a simple $\texttt{Power Law}$ mass distribution with less structure than $\texttt{Broken Power Law + 2 Peaks}$. The $\texttt{Power Law}$ model is based on describing the primary mass, $m_1$, and mass ratio, $q$ by a power law 
\begin{align}
    p_\mathrm{pow}(x \vert \gamma, x_\mathrm{min}, x_\mathrm{max}) \propto x^\gamma
\end{align}
where $\gamma$ is the power law index and $\{x_\mathrm{min}, x_\mathrm{max}\}$ are used to normalize the distribution.
Our full $\texttt{Power Law}$ model is therefore given by
\begin{equation}
\begin{split}
    \pi(m_1, q \mid \boldsymbol{\Lambda}_{m})
    &\propto p_{\mathrm{pow}}\!\left(
        q \mid \beta, \frac{m_{1,\mathrm min}}{m_{1}}, 1
    \right) \\
    &\quad \times p_{\mathrm{pow}}\!\left(
        m_1 \mid \alpha_1, m_{1,\mathrm{min}}, m_{1,\mathrm{max}}
    \right).
\end{split}
\end{equation}
where $\boldsymbol{\Lambda}_{m} = \{\alpha_1, m_\mathrm{1,min}, m_\mathrm{1,max}, \beta \}$ are defined as in the Appendix of \cite{LIGOScientific:2025pvj}. 
We also consider an alternative spin distribution, denoted \texttt{Beta Spins}, whereby the spin magnitudes, $\chi_i$, follow a beta distribution
\begin{equation}
    \pi(\chi_i \mid \alpha_\chi, \beta_\chi) \propto \chi_i^{\alpha_\chi - 1}(1-\chi_i)^{\beta_\chi - 1}
\end{equation}
where $\alpha_\chi, \beta_\chi > 1$, and the spin tilt distribution is fixed to being isotropic. 
This is a specific case of the default spin model used in~\cite{KAGRA:2021duu}. 
However, in GWTC-4.0 the constrained Beta distribution was replaced as the default spin-magnitude model by a truncated Gaussian, which allows for greater flexibility near the boundaries. 
In particular, the constrained Beta distribution forces the probability density to vanish as $\chi \to 0$ and $\chi \to 1$.
Nevertheless, we use this model to help gauge the impact of astrophysical spin modeling on our inference. 

Likewise, we extend Eq.~\ref{eq:esgb_pop_model} to allow for a secondary peak with the so-called \texttt{Double Truncated Gaussian} model
\begin{align}\label{eq:esgb_pop_model_alt}
\pi(\sa \mid \boldsymbol{\Lambda}_\mathrm{EsGB})
  &\propto w \,\mathcal{N}_\mathrm{T}(\sa \mid \mu_{\alpha,1}, \sigma_{\alpha,1}) \nonumber\\
  &\; + (1-w)\,\mathcal{N}_\mathrm{T}(\sa \mid \mu_{\alpha,1} + \delta\mu_\alpha, \sigma_{\alpha,2}),
\end{align}
where $\boldsymbol{\Lambda}_\mathrm{EsGB} = \{\mu_{\alpha,1}, \sigma_{\alpha,1}, \delta\mu_\alpha, \sigma_{\alpha,2}, w\}$.
Here, $\delta\mu_\alpha$ is the shift of the secondary peak with respect to the first peak, while $\sigma_{\alpha,1}$ and $\sigma_{\alpha,2}$ are the standard deviations of the first and second peaks respectively, and $w$ is a mixing fraction that weights the prominence of the two peaks. We choose the following priors: $\pi(\sigma_{\alpha,1}) = \pi(\sigma_{\alpha,2}) = \pi(\sigma_\alpha) \sim \mathcal{U}(0.01,5) \; \mathrm{km}$ and $\pi(\delta\mu_\alpha) = \pi(\mu_{\alpha,1}) \sim \mathcal{U}(0,5) \; \mathrm{km}$ to avoid double counting. 
If we allow negative values of $\delta\mu_\alpha$, there would be a symmetry associated to the labeling of the peaks. 
Furthermore, as $\delta\mu_{\alpha} \rightarrow 0$, the components are exchangeable under $w \rightarrow 1 - w$ and $\sigma_{\alpha,1} \leftrightarrow \sigma_{\alpha,2}$, which is where we find the posterior concentrates.

\subsection{Astrophysically Agnostic Likelihood}
\label{sec:astrophysically_agnostic_likelihood}
We now consider an astrophysically agnostic approach in which, rather than jointly inferring the astrophysical population, we retain the priors on the binary parameters adopted in the individual-event analyses and neglect selection effects.
The objective is to derive a population-level constraint on $\sa$ that depends only on the single-event analyses, at the cost of fixing the astrophysical distribution to the analysis priors.
We write the full parameter vector as $\boldsymbol{\theta}_i = (\sai, \boldsymbol{\vartheta}_i)$, where $\boldsymbol{\vartheta}_i$ denotes the usual GR binary parameters. 
As described in Sec.~\ref{sec:corrections_to_waveform_phase}, we reweight to priors that are uniform in $\sa$ and therefore independent of $\vartheta$. 
We can therefore factorize the priors as $\pi_i^{\rm PE}(\sai,\boldsymbol{\vartheta}_i)=\pi_i^{\rm PE}(\sai)\pi_i^{\rm PE}(\boldsymbol{\vartheta}_i)$.  
This factorization is exact up to a redshift-dependent upper bound $\sa_{\rm max} / (1 + z_i)$ inherited from the detector-frame priors, though this lies beyond the region of posterior and population support considered here.

Following the hierarchical approach of~\cite{Isi:2019asy}, we model the inferred event-level couplings $\sai$ as being conditionally independent draws from a common population, whose distribution is described by the conditional prior
\begin{align}
    \pi(\sai | \boldsymbol{\Lambda}_\mathrm{EsGB}) &= \mathcal{N}_T (\sai | \mu_\alpha, \sigma_\alpha),
\end{align}
where $\boldsymbol{\Lambda}_\mathrm{EsGB} = (\mu_\alpha,\sigma_\alpha)$. 
As described in Sec.~\ref{sec:population_models}, $(\mu_\alpha, \sigma_\alpha)$ characterize the location and scale of the parent Gaussian. 
We adopt the normalization and hyperpriors described there. 

Our goal is to infer the hyperparameters $\bL$ from data obtained for $N_{\rm obs}$ events. 
Using Bayes' theorem, we have that~\cite{Isi:2019asy}
\begin{align}
    \label{eq:esgb_hyperposterior}
    p(\boldsymbol{\Lambda}\mid\{\boldsymbol{d}_i\}) &\propto \mathcal{L} (\{\boldsymbol{d}_i\}\mid\boldsymbol{\Lambda})\, \pi(\boldsymbol{\Lambda}) \nonumber\\
    &\propto \pi(\boldsymbol{\Lambda}) \prod_{i=1}^{N_{\rm obs}}\mathcal{L}(\boldsymbol{d}_i\mid\boldsymbol{\Lambda}),
\end{align}
where $\pi(\bL)$ denotes the hyperpriors. 
The second line follows from the conditional independence of the events given $\bL$. 
Here we explicitly neglect selection effects, so unlike Eq.~\ref{eq:hyperlikelihood}, no factors of $\xi(\bL)^{-1}$ appear. 
Each event contributes a likelihood for the hyperparameters that can be obtained by marginalizing over its coupling
\begin{align}
\mathcal{L} (\boldsymbol{d}_i | \bL) &= \displaystyle\int^{\infty}_0 \mathrm{d} \sai \, \bar{\mathcal{L}}_i(\boldsymbol{d}_i \mid \sai) \, \pi(\sai | \bL).
\end{align}
Here, $\bar{\mathcal{L}}_i(\boldsymbol{d}_i \mid \sai)$ denotes the single-event likelihood marginalized over the GR binary parameters $\boldsymbol{\vartheta}_i$, 
\begin{align}
\label{eq:marginalized_likelihood_over_astro}
\bar{\mathcal{L}}_i (\boldsymbol{d}_i \mid \sai) &= \displaystyle\int \mathrm{d} \boldsymbol{\vartheta}_i \, \mathcal{L}(\boldsymbol{d}_i | \sai, \boldsymbol{\vartheta}_i) \, \pi^{\rm PE}_i (\boldsymbol{\vartheta}_i | \sai),
\end{align}
where $\pi^{\rm PE}_i (\boldsymbol{\vartheta}_i | \sai)$ denotes the priors used in the single-event analyses. 
Our choice of priors just reduces this to $\pi^{\rm PE}_i (\boldsymbol{\vartheta}_i | \sai) = \pi^{\rm PE}_i (\boldsymbol{\vartheta})$.
Combining the event contributions allows to write the hierarchical likelihood as 
\begin{align}
\label{eq:hyperlikelihood_esgb_only}
    \mathcal{L} (\{\boldsymbol{d}_i\}\mid\boldsymbol{\Lambda}) &= \prod_{i=1}^{N_{\rm obs}} \int_0^\infty \mathrm{d} \sai\, \overline{\mathcal{L}}_i(\boldsymbol{d}_i \mid \sai)\, \pi(\sai \mid \boldsymbol{\Lambda}).
\end{align}

We evaluate these integrals using the individual event-level posteriors. 
Using Bayes' theorem, we can recycle the posteriors~\cite{Thrane:2018qnx}, giving
\begin{align}
\label{eq:marginalized_likelihood_from_posterior}
    \overline{\mathcal{L}}_i(\boldsymbol{d}_i \mid \sai)
    &= \mathcal{Z}_i(\boldsymbol{d}_i)\,
    \frac{p_i({\sai}\mid \boldsymbol{d}_i)}{\pi_i^{\rm PE}({\sai})}
    {\propto p_i(\sai\mid \boldsymbol{d}_i),}
\end{align}
where $\mathcal{Z}_i(\boldsymbol{d}_i)$ is the individual-event evidence.  
The equality holds whenever $\pi_i^{\rm PE}(\sai)>0$, and the last proportionality follows from our choice of uniform  priors~\cite{Isi:2019asy}.
Substituting this expression into Eq.~\eqref{eq:hyperlikelihood_esgb_only}, and absorbing the evidences and constant prior densities into a factor independent of $\boldsymbol{\Lambda}$, gives
\begin{align}
\label{eq:hyperlikelihood_esgb_recycling}
    \mathcal{L} (\boldsymbol{d}_i \mid \boldsymbol{\Lambda}) &\propto \prod_{i=1}^{N_{\rm obs}} \int_0^\infty \mathrm{d}\sai\, p_i(\sai\mid \boldsymbol{d}_i)\, \pi(\sai\mid\boldsymbol{\Lambda}).
\end{align}
The hyperposteriors follow from Eq.~\ref{eq:esgb_hyperposterior}. 
Using recycled posteriors in this way requires that the individual event priors are wide enough that they cover the region that contributes to the population integrals. 
For finite priors, and a population model with support over the domain $[0,\infty)$, the omitted likelihood contributions should be negligible over the relevant hyperparameter region.  

The hyperposteriors derived here should be interpreted as a constraint on the coupling under the single-event priors, rather than an inference of the distribution of $\sa$ in either the astrophysical or the detected populations. 
In particular, the latter would require conditioning each event likelihood on our detection thresholds~\cite{Mandel:2018mve}.
Since no selection function is required, the O1 and O2 events can be included at no additional cost, which allows us to gauge their impact on the overall constraints.

\subsection{Common Coupling \& Multiplying Likelihoods} \label{sec:common_coupling_and_multiplying_likelihoods}
The final likelihood model we consider imposes the universal coupling of shift-symmetric EsGB \textit{a priori}. 
As shown in~\cite{Zimmerman:2019wzo}, the posterior on a beyond-GR parameter shared by all events can be obtained by multiplying the marginalized likelihoods of the individual events,
\begin{equation}
\label{eq:multiply_likelihoods}
    p(\sa | \{\boldsymbol{d}_i\}) \propto \pi(\sa)\prod_{i=1}^{N_\mathrm{obs}} \mathcal{L}(\boldsymbol{d}_i|\sa),
\end{equation}
where $\mathcal{L}(\boldsymbol{d}_i|\sa)$ is the marginalized per-event likelihood defined as in Eq.~\ref{eq:marginalized_likelihood_over_astro}. 
This is again evaluated from the recycled posterior samples via Eq.~\ref{eq:marginalized_likelihood_from_posterior}. We adopt a uniform prior of $\pi(\sa) \sim \mathcal{U}(0,5) \; \mathrm{km}$, which is the same range as the hyperprior on $\mu_{\alpha}$. 

This construction is the $\sigma_{\alpha} \rightarrow 0$ limit of the hierarchical model, in which the \texttt{Truncated Gaussian} tends to a delta function,
\begin{equation}
    \lim_{\sigma_\alpha \rightarrow 0} \pi(\sa|\mu_\alpha, \sigma_\alpha) \sim \delta(\sa - \mu_\alpha),
\end{equation}
such that Eq.~\ref{eq:hyperlikelihood_esgb_only} reduces to $\prod_i \bar{\mathcal{L}}(\boldsymbol{d}_i | \mu_{\alpha})$ and Eq.~\ref{eq:esgb_hyperposterior} to Eq.~\ref{eq:multiply_likelihoods}. 
Although our hyperpriors actually exclude $\sigma_\alpha = 0$, the lower bound of $0.01\,\mathrm{km}$ is far below the width of any event posterior, so the common-coupling model is effectively contained within the hierarchical analysis.

\subsection{Common Coupling with Astrophysical Modeling}
\label{sec:common_coupling_with_astrophysical_modeling}
Although multiplying likelihoods allows us to impose a universal coupling, it fundamentally neglects astrophysical modeling and selection effects. 
To help isolate the impact of each of these assumptions, we also perform a joint analysis using the model in Sec.~\ref{sec:joint_astrophysical_and_esgb_likelihood} in the limit $\sigma_\alpha \rightarrow 0$. 
In this case, the EsGB population model reduces to a delta function at $\sa = \mu_\alpha$. 
However, this introduces an additional subtlety in that taking the limit $\sigma_{\alpha} \rightarrow 0$ of the Gaussian-smoothed distribution in Eq.~\eqref{eq:kde_closed_form}, assuming $\mu_\alpha > 0$, introduces infinities and all the cumulative distribution functions would tend to unity. Instead, we can implement a numerically suitable solution by realizing that the contribution of each event is equivalent to a reflected kernel density estimate of the astrophysically reweighted samples evaluated at the value of the common coupling. We provide additional details of this model in App.~\ref{app:gaussian_kernel_smoothing_of_posterior_samples}. We then proceed as normal and sample $(\sa, \boldsymbol{\Lambda}_\mathrm{astro})$ using the same priors on $\sa$ and the astrophysical hyperpriors, together with the same selection function as used in Sec.~\ref{sec:joint_astrophysical_and_esgb_likelihood}. 
A nice feature of this model is that the posterior on $\sa$ is a direct constraint on the coupling constant of shift-symmetric EsGB, and does not require us to construct a posterior predictive distribution.

\section{Results} \label{sec:results}

\begin{figure*}[t]
    \centering
    \includegraphics[width=\textwidth]{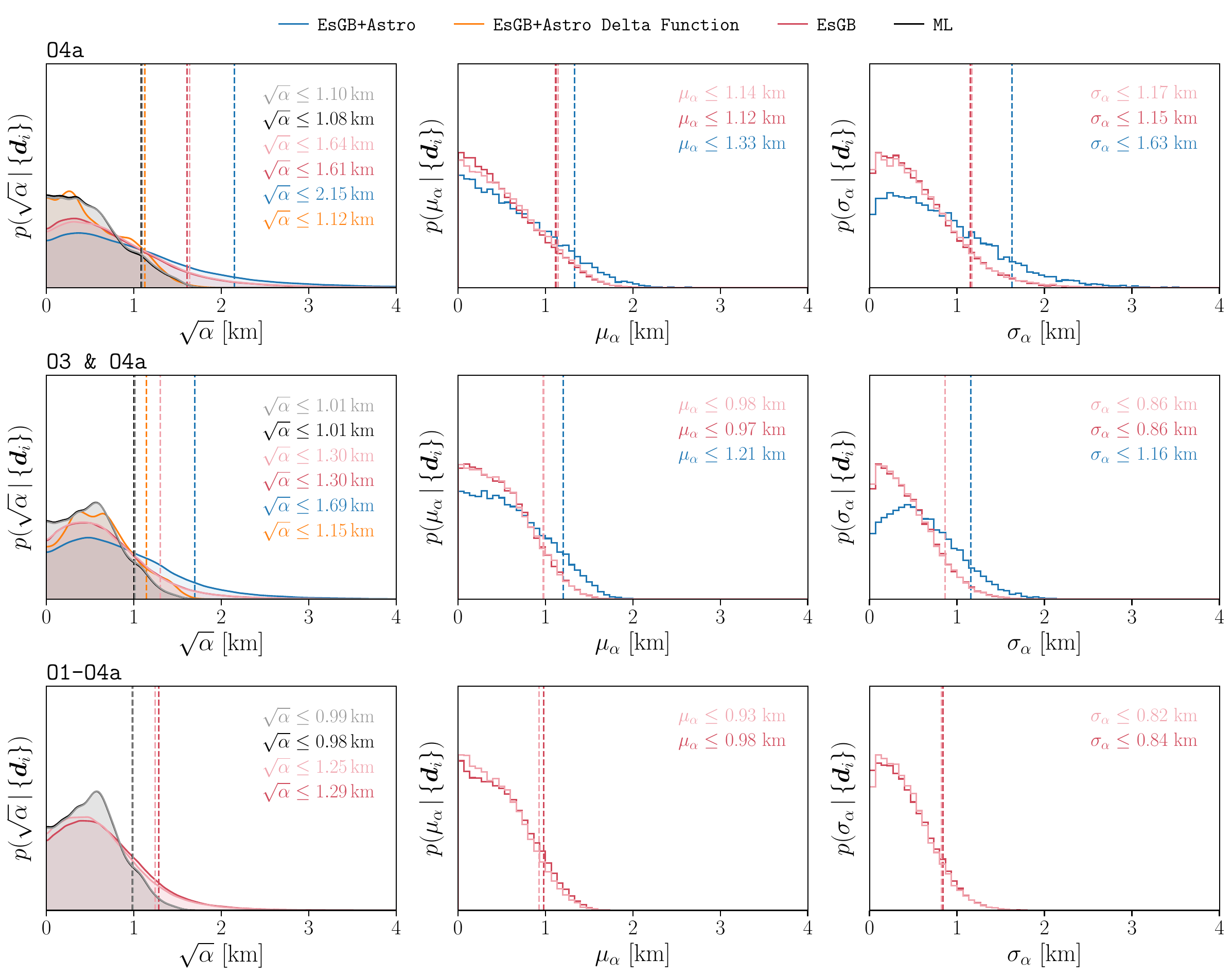}
    \caption{Posteriors comparison across the four likelihood constructions considered in this work. In the left column, we show the posterior predictive distributions from the hierarchical analyses of Sec.~\ref{sec:joint_astrophysical_and_esgb_likelihood} and Sec.~\ref{sec:astrophysically_agnostic_likelihood} against the posterior obtained from the common coupling hypotheses, as in Sec.~\ref{sec:common_coupling_and_multiplying_likelihoods} and Sec.~\ref{sec:common_coupling_with_astrophysical_modeling}. The middle and right columns show distributions on the \texttt{Truncated Gaussian} parameters, $\mu_\alpha$ and $\sigma_\alpha$. In each row, we specify the event selection in the top left corner; concatenation of this label with the entries of the legend gives the corresponding analysis (see Tab.~\ref{tab:events_and_constraints}). We denote the one-sided $90\%$ upper bound with dashed lines, quoting the value in each figure, and show analyses excluding events that violate the weak-coupling condition in a lighter shade. Note, \texttt{EsGB+Astro} does not appear in the \texttt{O1-O4a} analysis since our selection function does not allow us to include O1 and O2 events, as explained in Sec.~\ref{sec:joint_astrophysical_and_esgb_likelihood}.}
    \label{fig:alpha_comparison}
\end{figure*}

To keep track of the various results and analyses performed here, we define the specific nomenclature that will be used throughout this section in Tab.~\ref{tab:nomenclature}. Where data is plotted with a smooth curve, we have used Gaussian kernel density estimation, mirroring the data about $\sa = 0$ and using a bandwidth determined by Scott's rule. Additionally, we compute the weak-coupling parameter for each population analysis with the following procedure: We take $N$ samples of $\sa$ from the posterior distribution (or posterior predictive distribution). For each $\sa$ sample, we take a single sample from $m_2$ for each event in the analysis, and determine the minimum secondary mass from this set. Using these values, we calculate $\zeta$ for each sample, and build a distribution on $\zeta$ from $N$ draws. The value of $\zeta$ quoted for each population analysis corresponds to the 90\% upper bound on this distribution \footnote{We also perform an additional computation of $\zeta$ for the population analyses (in a similar manner to that of \cite{Perkins:2021mhb} for single events), whereby we calculate $\zeta$ using the derived 90\% upper bound on $\sa$ and the lowest median value of $m_2$ across all events used in the analysis. Again, we find our conclusions are not affected when using this method.}. 

\begin{table*}[ht]
    \centering
    \caption{Glossary of terms that are used frequently throughout this paper, specifically for the various analyses that are performed. For clarity, we group the analyses according to the likelihood used in the population analysis (see Sec.~\ref{sec:likelihood_construction}). We also present the 90\% upper bounds on $\sqrt{\alpha}$ and $\zeta$ obtained from each analysis using the method described at the start of Sec.~\ref{sec:results}. In brackets, we show the corresponding values for analyses that omit events that violate the weak-coupling condition.
    Values of $\zeta$ that exceed the weak-coupling bound $\zeta \leq 0.5$ are shown in bold.}
    \label{tab:nomenclature}
    \setlength{\tabcolsep}{0.0cm}
    \renewcommand{\arraystretch}{1}

    \newcommand{\rowtop}{\rule{0pt}{3.0ex}}
    \newcommand{\rowbot}{\rule[-1.4ex]{0pt}{0pt}}

    \rowcolors{2}{white}{lightblue}

    \begin{tabular}{
    @{}
    >{\minipage[c]{0.21\textwidth}\raggedright\arraybackslash\rowtop}
    l
    <{\unskip\rowbot\endminipage\hspace{0.01\textwidth}}
    >{\minipage[c]{0.59\textwidth}\raggedright\arraybackslash\rowtop}
    l
    <{\unskip\rowbot\endminipage\hspace{0.01\textwidth}}
    >{\minipage[c]{0.10\textwidth}\centering\arraybackslash\rowtop}
    l
    <{\unskip\rowbot\endminipage}
    >{\minipage[c]{0.10\textwidth}\centering\arraybackslash\rowtop}
    l
    <{\unskip\rowbot\endminipage}
    @{}
    }
        \hline\hline

        \rowcolor{white}
        \textbf{Analysis} & \textbf{Description} & $\sqrt{\alpha}$ [km] & $\zeta$ \\
        \hline\hline

        \rowcolor{white}
        \multicolumn{4}{@{}l@{}}{\global\rownum=1\relax\rowtop\textbf{Joint Astrophysical \& EsGB Likelihood (Sec.~\ref{sec:joint_astrophysical_and_esgb_likelihood})}\rowbot} \\
        \hline

        \texttt{O4a EsGB+Astro} &
        Individual event samples obtained using IMRPhenomXPHM-SpinTaylor with EsGB corrections added as in Sec.~\ref{sec:corrections_to_waveform_phase}. Population analysis includes the following models: \texttt{Broken Power Law + 2 Peaks}, \texttt{Gaussian Component Spins}, \texttt{Power Law Redshift} and \texttt{Truncated Gaussian} (Eq.~\ref{eq:esgb_pop_model}). Only the O4a events in Tab.~\ref{tab:events_and_constraints} are used in this analysis. &
        2.15 &
        0.309 \\
        \hline

        \texttt{O4a EsGB+Astro Delta Function} &
        As in \texttt{O4a EsGB+Astro}, but imposing a universal coupling, i.e.\ the $\sigma_\alpha \rightarrow 0$ limit of the \texttt{Truncated Gaussian} model. Allows for a direct bound on $\sa$. &
        1.12 &
        0.023 \\
        \hline

        \texttt{O3 \& O4a EsGB+Astro} &
        As in \texttt{O4a EsGB+Astro}, but with the inclusion of the O3 events in Tab.~\ref{tab:events_and_constraints}. &
        1.69 &
        0.206\\
        \hline

        \texttt{O3 \& O4a EsGB+Astro Power Law} &
        As in \texttt{O3 \& O4a EsGB+Astro}, but replacing the \texttt{Broken Power Law + 2 Peaks} with \texttt{Power Law}. (See Sec.~\ref{sec:population_models}). &
        1.72 &
        0.221 \\
        \hline

        \texttt{O3 \& O4a EsGB+Astro Beta Spins} &
        As in \texttt{O3 \& O4a EsGB+Astro}, but replacing the \texttt{Gaussian Component Spins} with \texttt{Beta Spins} (See Sec.~\ref{sec:population_models}). &
        1.86 &
        0.300 \\
        \hline

        \texttt{O3 \& O4a EsGB+Astro Power Law + Beta Spins} &
        As in \texttt{O3 \& O4a EsGB+Astro}, but replacing the following models: \texttt{Broken Power Law + 2 Peaks} with \texttt{Power Law} and \texttt{Gaussian Component Spins} with \texttt{Beta Spins} (See Sec.~\ref{sec:population_models}). &
        1.84 &
        0.293 \\
        \hline

        \texttt{O3 \& O4a EsGB+Astro incl. GW190814} &
        As in \texttt{O3 \& O4a EsGB+Astro}, but with the inclusion of GW190814 under the assumption that it is a BBH system. Additionally, we lower the prior on $m_{2,\mathrm{low}}$ from $3M_\odot$ to $1M_\odot$, since the secondary object of GW190814 falls into this range. &
        1.34 &
        \textbf{0.811} \\
        \hline

        \texttt{O3 \& O4a EsGB+Astro Double Gaussian} &
        As in \texttt{O3 \& O4a EsGB+Astro}, but replacing the  \texttt{Truncated Gaussian} model with the \texttt{Double Truncated Gaussian} model of Eq.~\ref{eq:esgb_pop_model_alt}. &
        2.06 &
        0.444\\
        \hline

        \texttt{O3 \& O4a EsGB+Astro Delta Function} &
        As in \texttt{O3 \& O4a EsGB+Astro}, but imposing a universal coupling, i.e.\ the $\sigma_\alpha \rightarrow 0$ limit of the \texttt{Truncated Gaussian} model. Allows for a direct bound on $\sa$. &
        1.15  &
        0.042 \\
        \hline

        \texttt{O3 \& O4a GR} &
        Individual event samples obtained from GWOSC \cite{KAGRA:2023pio, LIGOScientific:2025snk} (no EsGB corrections). Population analysis follows that of the GWTC-4.0 BBH population \cite{LIGOScientific:2025pvj}, but only
        using events from Tab.~\ref{tab:events_and_constraints}. &
        -- &
        -- \\
        \hline\hline

        \rowcolor{white}
        \multicolumn{4}{@{}l@{}}{\global\rownum=1\relax\rowtop\textbf{Astrophysically Agnostic Likelihood (Sec.~\ref{sec:astrophysically_agnostic_likelihood})}\rowbot} \\
        \hline

        \texttt{O4a EsGB} &
        As in \texttt{O4a EsGB+Astro}, but without concurrent modeling of the astrophysical population distributions. Only \texttt{Truncated Gaussian} is implemented. Additionally, we ignore selection effects here and do not include the selection function. &
        1.61\par\textit{(1.64)} &
        0.098\par\textit{(0.106)} \\
        \hline

        \texttt{O3 \& O4a EsGB} &
        As in \texttt{O4a EsGB}, but with the inclusion of the O3 events in Tab.~\ref{tab:events_and_constraints}. &
        1.30\par\textit{(1.30)} &
        0.072\par\textit{(0.071)} \\
        \hline

        \texttt{O1-O4a EsGB} &
        As in  \texttt{O4a EsGB}, but with the inclusion of the O1, O2 and O3 events in Tab.~\ref{tab:events_and_constraints}. &
        1.29\par\textit{(1.25)} &
        0.069\par\textit{(0.060)} \\

        \hline\hline

        \rowcolor{white}
        \multicolumn{4}{@{}l@{}}{\global\rownum=1\relax\rowtop\textbf{Common Coupling \& Multiplying Likelihoods (Sec.~\ref{sec:common_coupling_and_multiplying_likelihoods}).}\rowbot} \\
        \hline

        \texttt{O4a ML} &
        Multiplication of the likelihoods from the O4a events in Tab.~\ref{tab:events_and_constraints} using Eq.~\ref{eq:multiply_likelihoods}. &
        1.08\par\textit{(1.10)} &
        0.019\par\textit{(0.020)} \\
        \hline

        \texttt{O3 \& O4a ML} &
        As in \texttt{O4a ML}, but with the inclusion of the O3 events in Tab.~\ref{tab:events_and_constraints}. &
        1.01\par\textit{(1.01)} &
        0.025\par\textit{(0.025)} \\
        \hline

        \texttt{O1-O4a ML} &
        As in \texttt{O4a ML}, but with the inclusion of the O1, O2 and O3 events in Tab.~\ref{tab:events_and_constraints}. &
        0.98\par\textit{(0.99)} &
        0.023\par\textit{(0.023)} \\
        \hline\hline
    \end{tabular}
\end{table*}

The main result of this work is a set of population-informed constraints on $\sa$. Before discussing these constraints, we provide a brief, summarizing statement of the extended discussion in Appendix.~\ref{appendix:astro_dist_params} on the astrophysical distribution parameters: We find such parameters are broadly consistent between the \texttt{O3 \& O4a EsGB+Astro} and \texttt{O3 \& O4a GR} analyses, with no obvious correlations between the EsGB and astrophysical hyperparameters.

\subsection{Constraints on EsGB Hyperparameters}
\label{sec:constraints_on_esgb_hyperparameters}

Having discussed the relevance of $\mu_\alpha$ and $\sigma_\alpha$, and the hypotheses that relate to certain limits, we begin our discussion with an analysis of posteriors on these hyperparameters. 
In Fig.~\ref{fig:alpha_comparison}, the central and right columns show the 1D marginal posterior distributions on $\mu_\alpha$ and $\sigma_\alpha$, for the analyses as described in Sec.~\ref{sec:joint_astrophysical_and_esgb_likelihood}, Sec.~\ref{sec:astrophysically_agnostic_likelihood} and Sec.~\ref{sec:common_coupling_and_multiplying_likelihoods}. 
In all analyses, the posterior support for $\mu_{\alpha}$ peaks near $\mu_{\alpha} = 0$ and the posteriors on $\sigma_{\alpha}$ are bounded from above, so our results are manifestly consistent with GR. 
In the astrophysically agnostic analyses, $\sigma_{\alpha}$ also peaks near zero. 
In the joint \texttt{EsGB+Astro} analyses, however, the posteriors on $\sigma_{\alpha}$ have a peak that is slightly shifted away from zero.
However, as discussed in Sec.~\ref{sec:population_models}, a non-zero $\sigma_\alpha$ is not a prediction made in either GR or shift-symmetric EsGB. 
We do not interpret the slight shift in the posterior away from $\sigma_\alpha = 0$ as physical, but as being representative of single-event and population modeling systematics.

Across the models considered, we investigate the impact of event selection by omitting events from various observing runs. In Fig.~\ref{fig:alpha_comparison}, each row corresponds to analyses using different sets of events. 
In the joint astrophysical and EsGB modeling case, the impact of omitting O3 events is small, with the 90\% C.I. on $\mu_\alpha$ varying by $\simeq 0.12\; \mathrm{km}$ and that of $\sigma_\alpha$ by $\simeq 0.47\; \mathrm{km}$, suggesting that bound is still data-limited. 
For the astrophysically agnostic analyses, we similarly find a small impact, with the 90\% C.I. on $\mu_\alpha$ changing by $\simeq 0.15 \; \mathrm{km}$ and $\sigma_\alpha$ by $\simeq 0.29\; \mathrm{km}$. 
The lack of selection effects here means that we can also quantify the impact of omitting events from O1 and O2, finding a negligible impact with changes of $\simeq 0.01\; \mathrm{km}$ and $\simeq 0.02 \; \mathrm{km}$ for $\mu_\alpha$ and $\sigma_\alpha$, respectively. While these values may be representative of the error in the joint astrophysical and EsGB analysis due to the omission of O1 and O2 events, one also needs to account for the non-trivial impact these events would have on the astrophysical modeling. 
Unlike~\cite{Payne:2023kwj}, we do not find that neglecting astrophysical modeling produces a spurious deviation from GR. 
That said, the agnostic analyses typically yield \textit{tighter} bounds than the joint analysis. 
The agnostic results should be treated with due caution, and not necessarily treated as a tighter, more reliable constraint. 

\begin{figure*}[t]
    \centering
    \includegraphics[width=\textwidth]{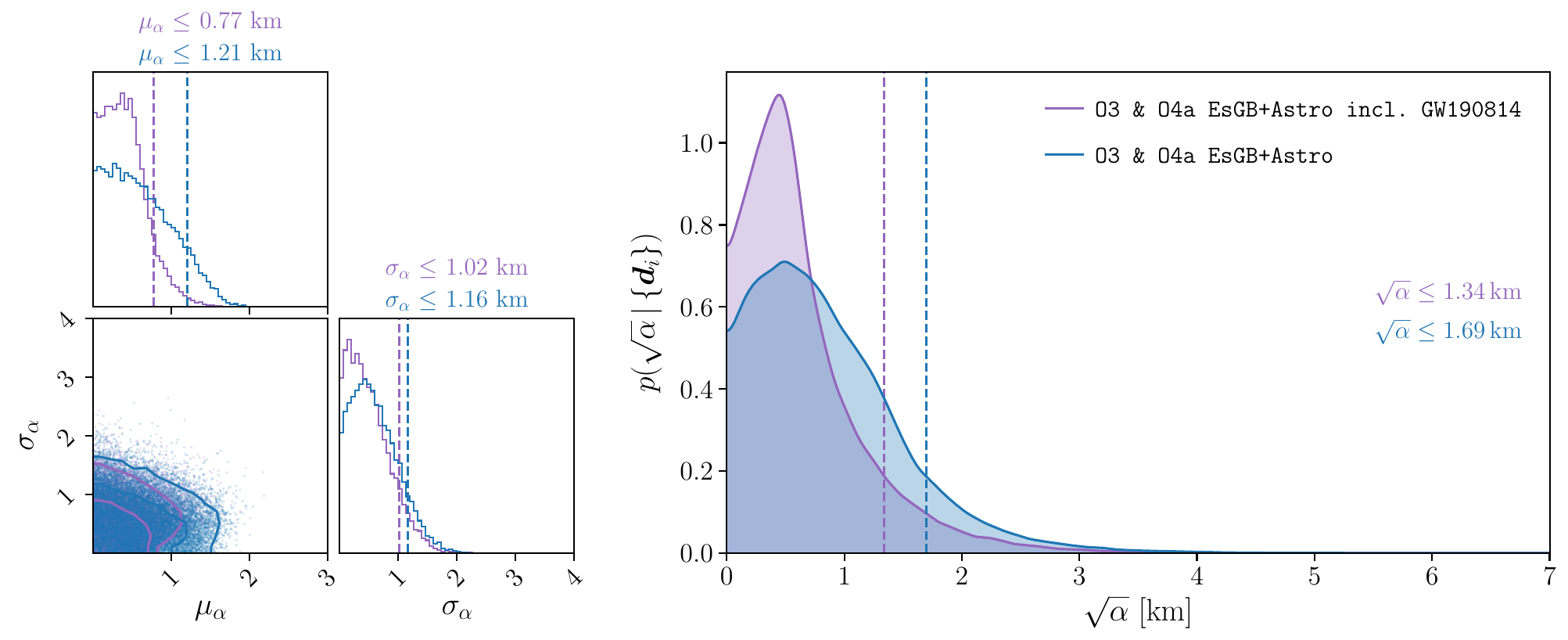}
    \caption{Left: Comparison of the EsGB hyperparameters between the $\texttt{O3 + O4a EsGB+Astro}$ and the $\texttt{O3 + O4a EsGB+Astro incl. GW190814}$ analyses.
    The inclusion of GW190814, under the BBH hypothesis, has a large (moderate) effect on $\mu_\alpha$ ($\sigma_\alpha$), resulting in a tighter constraint on $\sa$. Right: PPD on $\sa$ for the two analyses, smoothed with Gaussian kernels. We additionally note that including GW190814 tightens the bound on $\sa$ to a similar extent as adding O3 events to the $\texttt{O4a EsGB+Astro}$ analysis, but has the adverse effect of driving the 90\% upper bound of the PPD outside the weak-coupling regime.}
    \label{fig:esgb_corner_ppd_w_GW190814}
\end{figure*}

Similarly, the inclusion of selection effects in the joint astrophysical and EsGB analyses prevents us from omitting events that violate the weak-coupling condition. However, the astrophysically agnostic analysis is not restricted in the same sense, so we perform analyses with such events removed (shown by light red lines in Fig.~\ref{fig:alpha_comparison}). Once again, we find a negligible difference which is consistent with expectations; since weak-coupling violating events typically give large bounds on $\sqrt{\alpha}$, the corresponding event likelihoods are approximately flat in the range of $\sqrt{\alpha}$ that is constrained by the population. This is in contrast to including an event with a significantly tighter constraint than the rest of the population. As an example, we compare the \texttt{O3 \& O4a EsGB+Astro} analysis with and without GW190814 in Fig.~\ref{fig:esgb_corner_ppd_w_GW190814}. Since the likelihood of this event is steep around it's 90\% C.I. on $\sqrt{\alpha}$ ($\simeq 0.64$km), the posterior on $\mu_\alpha$ shifts in response to this, with the 90\% upper bound on $\mu_{\alpha}$ decreasing from $1.21$ to $0.77$km $(\simeq 36\%)$, and that of the PPD from $1.69$ to $1.34$km $(\simeq 21 \%)$.  
As noted in Tab.~\ref{tab:nomenclature}, the inclusion of GW190814 requires the lower bound of $\pi(m_{2,\rm low})$ to be dropped from $3 M_\odot$ to $1M_\odot$. We perform an additional analysis consistent with \texttt{O3 \& O4a EsGB+Astro} (excluding GW190814), but with this change in the prior. 
We find a negligible difference, suggesting that this result is not prior driven. 
We stress that the weak-coupling violation reported in Tab.~\ref{tab:nomenclature} is a property of the PPD, not of the data. GW190814 alone gives $\sa \leq 0.64\,\mathrm{km}$ with $\zeta = 0.047$. Under a common coupling, the combined bound is expected to be at least as tight, and would therefore satisfy the weak-coupling condition. 
The PPD is broader than both the single-event and the combined bound because it also includes the event-to-event scatter $\sigma_\alpha$.

\subsection{Population Constraints on $\sa$}
Having obtained the hyperposteriors, we can summarize our constraints on $\sa$ in different complementary ways.
First, we can consider the marginal posterior on $\mu_\alpha$, which constrains the location of the population distribution and, in the limit $\sigma_\alpha \rightarrow 0$, describes the common coupling scenario.
Second, we can consider the posterior predictive distribution (PPD), which describes the distribution of $\sa$ for a hypothetical new event drawn from the inferred population, before conditioning on the data from that event~\cite{Gelman:2013BDA}.
This incorporates uncertainty in the population hyperparameters and is obtained by marginalizing the population model over the hyperposterior~\cite{Isi:2019asy},
\begin{align}
\label{eq:ppd}
    p(\sa \mid \{\boldsymbol{d}_i\}) &= \int \mathrm{d}\boldsymbol{\Lambda}\, \pi(\sa \mid \boldsymbol{\Lambda})\, p(\boldsymbol{\Lambda} \mid \{\boldsymbol{d}_i\}) \nonumber\\
    &\approx \frac{1}{N_\Lambda}\sum_{k=1}^{N_\Lambda} \mathcal{N}_{\mathrm{T}}\big(\sa \mid \mu_\alpha^{k}, \sigma_\alpha^{k}\big).
\end{align}
The second line corresponds to a Monte Carlo estimate of the integral using $N_{\Lambda}$ samples $(\mu^k_{\alpha},\sigma^k_{\alpha})$ drawn from the hyperposterior $p(\boldsymbol{\Lambda}\mid \lbrace \boldsymbol{d}_i \rbrace)$.
By marginalizing over both hyperparameters, the PPD incorporates uncertainty in the location and width of the population distribution, as well as event-to-event scatter.
As such, it generally differs from the marginal posterior on $\mu_\alpha$, which describes only the location parameter of the underlying distribution, and the posterior on $\sa$ constructed by multiplying the likelihoods. 

These distinctions are particularly important in the context of shift-symmetric EsGB, where $\alpha$ is a universal constant and the underlying distribution of $\sa$ should have zero intrinsic width.
In our hierarchical model, this corresponds to the limit $\sigma_\alpha \rightarrow 0$, where the truncated Gaussian reduces to $\delta(\sa-\mu_\alpha)$.
If we impose this limit in the hierarchical likelihood, the PPD reduces to the posterior on a universal coupling, so long as we fix the remaining modeling assumptions.
The marginal posterior on $\mu_\alpha$ obtained when $\sigma_\alpha$ is allowed to vary, however, is not equivalent to the posterior obtained by imposing $\sigma_\alpha = 0$.

By allowing a finite population width, our hierarchical analysis relaxes the assumption of a universal coupling.
Although a non-zero $\sigma_\alpha$ is not a physical prediction of shift-symmetric EsGB, it allows the model to incorporate event-to-event scatter beyond that expected from measurement uncertainty. 
Conversely, posterior support for $\sigma_\alpha$ does not necessarily imply genuine variation in the coupling, but may instead reflect limited statistical information or unmodelled systematics.
The PPD lets us constrain $\sa$ without imposing the common-coupling hypothesis \textit{a priori}.
Because it describes the distribution of couplings across the inferred population, rather than a shared value, its 90\% upper bound depends on the population modelling and should not be interpreted as a credible bound on the universal coupling. 
Unless otherwise stated, the 90\% upper bounds on $\sa$ quoted from our hierarchical analyses correspond to the one-sided credible intervals of the PPD. 
This complements the common-coupling analyses of Sec.~\ref{sec:common_coupling_and_multiplying_likelihoods} and Sec.~\ref{sec:common_coupling_with_astrophysical_modeling}, which impose universality and directly return posteriors for $\sa$.

We obtain two sets of PPDs on $\sa$, with and without astrophysical modeling, from the hyperposteriors of the likelihoods in Secs.~\ref{sec:joint_astrophysical_and_esgb_likelihood} and~\ref{sec:astrophysically_agnostic_likelihood}, respectively. 
For the O3 and O4a events, the 90\% upper bound on the PPD under joint astrophysical and EsGB modeling is $\sa \le 1.69 \,\mathrm{km}$.
This subsequently tightens to $\sa \le 1.30\,\mathrm{km}$ when the astrophysical population is fixed to the PE priors and selection effects are neglected.
This difference is likely primarily driven by the population width, as discussed in Sec.~\ref{sec:constraints_on_esgb_hyperparameters}.
The posterior on $\sigma_\alpha$ peaks away from zero in the joint analysis, but not in the agnostic analysis, with the resulting PPD inheriting the additional scatter. 
As such, the tighter agnostic bound reflects stronger modeling assumptions and not additional information.
We therefore adopt $\sa \le 1.69\,\mathrm{km}$ from \texttt{O3 \& O4a EsGB+Astro} as our main result.

\subsection{Robustness to Hyper-Model Choices}
\label{sec:robustness_to_hyper_model_choices}

\begin{figure*}[ht]
    \centering
    \includegraphics[width=\textwidth]{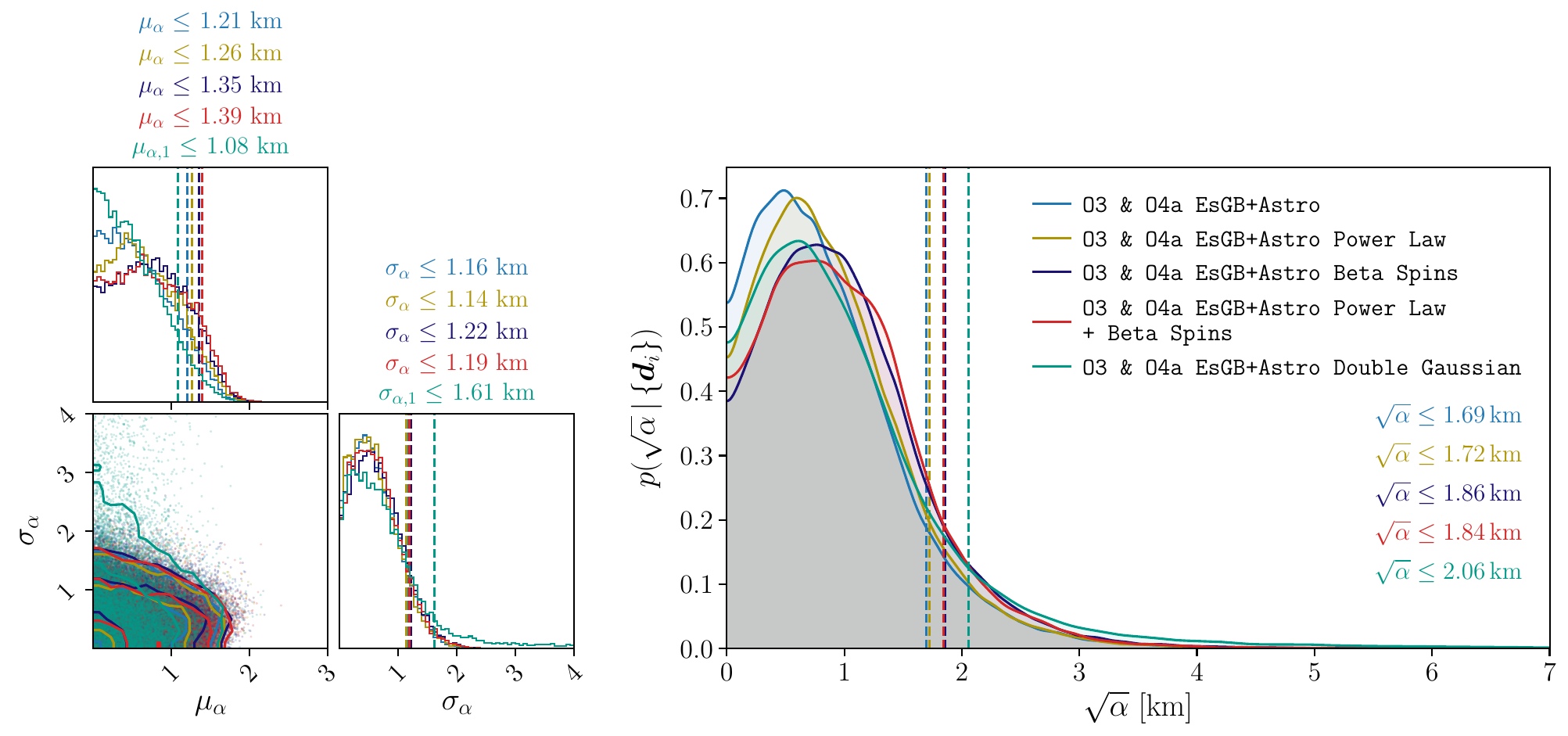}
    \caption{Left: Comparison of the EsGB hyperparameters between \texttt{O3+O4a EsGB+Astro} and those analyses that modify the hypermodels. We note that for \texttt{O3+O4a EsGB+Astro Double Gaussian}, $\mu_{\alpha,1}$ and $\sigma_{\alpha,1}$ corresponds to $\mu_\alpha$ and $\sigma_\alpha$ for the other analyses. Right: PPD on $\sa$ for each analysis, smoothed with Gaussian kernels. Across all models, we demonstrate broad consistency of the PPD on $\sa$, with errors on the 90\% C.I. on the order of $\Delta\sa \approx 0.37$.}
    \label{fig:esgb_corner_ppd_alt_models_all}
\end{figure*}

Our constraints on $\sa$ are consistent with the most recently reported constraints, as presented at the end of Sec.~\ref{subsec:einstein_scalar_gauss_bonnet_motivation}. To demonstrate the robustness of these constraints, we investigate the effect of altering the astrophysical population models in our analysis. Specifically, we make two changes: the first is to swap the $\texttt{Broken  Power Law + 2 Peaks}$ mass model for $\texttt{Power Law}$, while the second replaces the \texttt{Gaussian Component Spins} models with \texttt{Beta Spin}, as described in Sec.~\ref{sec:population_models}. We perform three additional analyses, with different combinations of the above models (see Tab.~\ref{tab:nomenclature}). In Fig.~\ref{fig:esgb_corner_ppd_alt_models_all}, we show that the choice of astrophysical hypermodels has a small impact on the infered EsGB hyperparameters (with variations $\simeq 0.18 \; \mathrm{km}$ and $\simeq 0.08 \; \mathrm{km}$ for $\mu_\alpha$ and $\sigma_\alpha$ across all astrophysical models considered). 

Likewise, we can also test the effect on our constraints of changing the EsGB hyper-model. In particular, we perform an analysis whereby the \texttt{Truncated Gaussian} model for $\sa$ is swapped for the \texttt{Double Truncated Gaussian} counterpart, which includes additional structure beyond a single peak (See Eq.~\ref{eq:esgb_pop_model_alt}). In Fig.~\ref{fig:esgb_corner_ppd_alt_models_all}, we demonstrate broad consistency between the parameters associated with the first peak of the \texttt{Double Truncated Gaussian} model and those of the \texttt{Truncated Gaussian} model. We note that the the posteriors on $\delta\mu_\alpha$, $\sigma_{\alpha, 2}$ and $w$ show little evidence for the presence of a secondary peak, with strong support for the  $\delta\mu_\alpha = \sigma_{\alpha, 2} \rightarrow 0$ and $w \rightarrow 1$ limits. However, since posterior support for the parameters of the second peak do not completely vanish, $\mu_{\alpha,1}$ and $\sigma_{\alpha,1}$ modify due to degeneracies with the parameters of the second peak. For example, $w \simeq 0$ samples suppress the first peak, which effectively flattens the likelihood over the range of $\sigma_{\alpha,1}$ values considered, leading to the extended tail. Additionally, we show the PPD for both models, showing clearly that no noticeable secondary peak is fitted to the data, but rather an extended tail arises for the \texttt{Double Truncated Gaussian} model. This in turn leads to the increase of the 90\% C.I. on $\sa$ of $\simeq 0.37\; \mathrm{km}$. 
As such, we conclude that the constraints provided in this work are not significantly influenced by hyper-model choices and the results are primarily data-driven.

\subsection{Constraints on the Common-Coupling Hypothesis}

With the \textit{a-priori} assumption that $\sigma_\alpha \rightarrow 0$, we can obtain a posterior directly on $\sa$ by multiplying the single event likelihoods as described in Sec.~\ref{sec:common_coupling_and_multiplying_likelihoods}. 
Unlike the hierarchical analyses of Sec.~\ref{sec:joint_astrophysical_and_esgb_likelihood} and Sec.~\ref{sec:astrophysically_agnostic_likelihood}, the likelihood multiplication approach allows us to quote a direct bound on $\sa$, which is conditioned on the above assumption. In Fig.~\ref{fig:alpha_comparison}, we present the posteriors on $\sa$ from the \texttt{O4a ML}, \texttt{O3 \& O4a ML} and \texttt{O1-O4a ML} analyses, explicitly showing the 90\% upper bounds, which range from $\sa \simeq 0.98 \; \mathrm{km}$ to $\sa \simeq 1.08 \; \mathrm{km}$ depending on the event selection. Notably, each distribution is tighter than the corresponding hierarchical analyses, since the PPDs incorporate the uncertainty from $\sigma_\alpha$ by construction. We also find a minor impact
of the distributions on the event selection as shown by the values quoted above, with $\Delta \sa \simeq 0.1 \; \mathrm{km}$ from including O1, O2, O3a and O3b events. Likewise, we find a negligible impact from the omission of events that violate the weak-coupling condition, since the likelihood of such events are flat in the range of $\sa$ already constrained by the other events (see the discussion at the end of Sec.~\ref{sec:constraints_on_esgb_hyperparameters}), and there is no astrophysical modeling to be impacted. 

While multiplying likelihoods provides a direct test of the common-coupling hypothesis, it neglects astrophysical modeling and selection effects which makes it difficult to isolate the impact of each of the modeling choices. 
We therefore perform a separate analysis in which we take the $\sigma_\alpha \rightarrow 0$ limit of the \texttt{Truncated Gaussian} model in \texttt{O3 \& O4a EsGB+Astro}, reducing the EsGB population to a delta function at $\sa = \mu_\alpha$, which we denote \texttt{O3 \& O4a EsGB+Astro Delta Function} (see Sec.~\ref{sec:common_coupling_with_astrophysical_modeling}).
Since this construction keeps the selection effects, it is restricted to the same event selection as the other joint analyses.
In Fig.~\ref{fig:alpha_comparison}, we compare this analysis, together with \texttt{O4a EsGB+Astro Delta Function}, to the other analyses considered in this work. 
For O4a, the 90\% upper bound agrees with that obtained from multiplying the likelihoods to within $\Delta\sa \simeq 0.04\,\mathrm{km}$, suggesting that under a common coupling, astrophysical modeling plays a secondary role.
For O3 and O4a, however, the difference increases to $\Delta\sa \simeq 0.14\,\mathrm{km}$, and the bound from the delta-function analysis loosens slightly relative to O4a alone. 
In contrast, the bound obtained from multiplying likelihoods tightens. 
This difference could be driven by a few different factors. 
This may indeed be caused by the astrophysical modeling, with a handful of events from O3 contributing to the shift in the $\sqrt{\alpha}$ posterior. However, this may also be an artifact of the delta function EsGB model. As described in App.~\ref{app:gaussian_kernel_smoothing_of_posterior_samples}, the singular delta function is replaced by a mirrored set of Gaussian kernels centered on $\pm\mu_\alpha$ with a width determined by Scott's rule. 
For all samples of $\mu_\alpha$, the effective sample size of the monte carlo integration is small, since only a handful of samples overlap with these narrow Gaussians. 
As such, the posterior is likely ``under-sampled'', hence the non-smooth shape of the posteriors in Fig.~\ref{fig:alpha_comparison}. 
However, given the similarity between the two distributions, we do not believe that these issues significantly impact our results.

Given these points, the broad consistency between the posterior on $\sa$ from the common-coupling models and the PPDs obtained from the hierarchical approaches serves as a consistency check across the assumptions made in each population analysis. In particular, the similarity between these distributions implies that the common-coupling assumption is a reasonable one to make given current detector sensitivity and modeling capabilities. The data seemingly drives this hypothesis in the hierarchical analyses (up to potential modeling systematics), where no such assumption is made. Therefore, we do not find strong evidence for a non-universal coupling in shift-symmetric EsGB. We end this discussion with the important caveat that while comparisons between these distributions are enlightening, they should not be interpreted in the same fashion; the PPD gives us information about the value of $\sa$ from the next event drawn from the infered population, while the common coupling approaches give more direct constraints on $\sa$.

\subsection{Testing Alternative EsGB Coupling Functions}

The form of the alternative EsGB hyper-model was specifically chosen, to enable a simultaneous opportunity to probe the form of the EsGB coupling function $f(\phi)$. As an example, we consider the family of functions that allow for both vacuum GR and scalarized solutions (via mechanisms such as spontaneous scalarization \cite{Doneva:2022ewd}), e.g. quadratic ($f(\phi) \sim \phi^2$) or exponential ($f(\phi) \sim 1-e^{-\beta \phi^2}$). In this case, the BBH population should comprise of two sub-populations: those that are un-scalarized and therefore indistinguishable from GR, and those that contain at least one scalarized progenitor. In this case, the model described in Sec.~\ref{sec:corrections_to_waveform_phase} would infer parameters consistent with GR ($\sa = 0$) for some events, while the rest would be consistent with EsGB ($\sa > 0$). Irrespective of the coupling function, $\sa$ is universal constant. Therefore, the events with $\sa > 0$ should share the same value, up to measurement uncertainty. Such a distribution of $\sa$ values (a sum of two delta functions) would not be naturally captured by the \texttt{Truncated Gaussian} model, so we employ the \texttt{Double Truncated Gaussian} model of Eq.~\ref{eq:esgb_pop_model_alt}, in which the expected distribution is found in the limit $\mu_{\alpha,1} = \sigma_{\alpha,1} = \sigma_{\alpha,2} \rightarrow 0$, $\delta\mu_{\alpha} \rightarrow \sa$. While we explicitly use PN corrections derived from shift-symmetric EsGB, we can still use them to perform a test for other flavours of EsGB, i.e. one would still be able to infer $\sa = 0$ for systems indistinguishable from GR, and $\sa > 0$ for scalarized systems. However, such analyses will certainly result in biased parameters, since the form of each PN correction is only applicable to shift-symmetric EsGB. As discussed in Sec.~\ref{sec:robustness_to_hyper_model_choices}, the \texttt{O3 \& O4a EsGB+Astro Double Gaussian} analysis shows that support for a secondary peak is very weak, with the data largely reducing the model to that of the \texttt{Truncated Gaussian} model as shown in Fig.~\ref{fig:esgb_corner_ppd_alt_models_all}. As a result, the PPD on $\sqrt{\alpha}$ is almost indistinguishable from that of \texttt{O3 \& O4a EsGB+Astro}, which clearly shows no additional feature beyond a single peak.

As a concluding remark to this section, we note that it is entirely plausible that the true $\sa$ (if non-zero) may be orders of magnitude smaller than the current upper bounds.  With current detector sensitivity and model systematics, we would therefore have seldom chance of resolving any double-peaked structure. As such, our 90\% C.I. on $\sa$ obtained from the \texttt{O3 \& O4a EsGB+Astro Double Gaussian} analysis, serves mainly as an error estimate due to beyond GR model choices (as in Sec.~\ref{sec:robustness_to_hyper_model_choices}), rather than a reliable upper bound on $\sa$ for EsGB coupling functions beyond the shift-symmetric flavor.

\section{Comparison to constraints of GW250114} \label{sec:comparison_to_constraints_of_gw250114}

Having discussed our population-informed constraints on EsGB, we now turn to comparisons with those obtained from GW250114\_082203 (hereafter GW250114), a binary black hole merger with the highest SNR of any event to date \cite{LIGOScientific:2025rid, LIGOScientific:2025wao}. It is shown in \cite{LIGOScientific:2025wao} that up to 2PN, the 90\% C.I. on the agnostic ppE parameters of GW250114 are smaller than those derived from a hierarchical analysis of GWTC-4.0, due to the high SNR. Noteably, this is not true for the -1PN term; since GW250114 is a roughly equal-mass, non-spinning system, dipole emission is minimized so it is expected that constraints on this parameter are comparatively weak. Here, we discuss the mapping of agnostic parameters to EsGB and the validity of constraints derived using this approach, allowing us to qualify how the above statements translate into the EsGB case.

\subsection{Mapping Agnostic Parameters to EsGB}

Agnostic, inspiral tests of GR are typically performed by adding a generic ppE parameter at a given PN order \cite{Yunes:2009ke, LIGOScientific:2019fpa, LIGOScientific:2020tif, LIGOScientific:2021sio, LIGOScientific:2026fcf}, which is stochastically sampled to obtain a posterior distribution; this is repeated for all PN orders one-by-one. In contrast to the process outlined in Sec.~\ref{sec:corrections_to_waveform_phase}, it is not physically robust to vary multiple PN orders simultaneously in the agnostic approach, as this leads to overfitting by introducing unphysical correlations between PN orders. Therefore, to map constraints from the agnostic framework to EsGB, the parameterized corrections at each PN order must be transformed individually. Let's take the -1PN correction as an illustrative example. In shift-symmetric EsGB, the -1PN correction takes the form
\begin{align}\label{eq:m1pn_correction}
    \delta \psi_{-2} \rightarrow - \frac{5\pi \alpha^2}{448M^4} \frac{(m_1^2s_2 - m_2^2s_1)^2}{\eta^5 M^4}
\end{align}
We can convert samples of $\delta \psi_{-2}$ to a distribution $p(\sa)$ by re-arranging Eq.~\ref{eq:m1pn_correction}, computing $\sa$ for each set of samples $(\delta \psi_{-2}, m_1,m_2,\chi_1,\chi_2)$ and applying the relevant Jacobian factor
\begin{equation}\label{eq:jacobian}
    \frac{\partial\sa}{\partial\delta\psi_{-2}} = \frac{\sa}{4\delta\psi_{-2}}
\end{equation}
to ensure the resulting distribution is in terms of a uniform prior on $\sa$. Via a change of variables, this prior distribution is uniform on $(\delta\psi_{-2}/C)^{1/4}$, where C absorbs all the mass and spin dependence of Eq.~\ref{eq:m1pn_correction}, as well as the numerical coefficient. Choosing a prior range $[ \delta\psi_{-2}^\mathrm{min}, \delta\psi_{-2}^\mathrm{max}]$, the upper bound on this distribution is therefore $(\delta\psi_{-2}^\mathrm{max}/C)^{1/4}$, where $C \sim (m_1^2s_2 - m_2^2s_1)^2$. This upper bound is conditioned on the sampled masses and spins and can in principle extend out to infinity. To maintain consistency with the theory specific case, whereby we explicitly set a prior $\pi(\sa) \sim \mathcal{U}(0, a)$, we truncate the transformed posterior at $\sa = a \;\mathrm{km}$, which is equivalent to fixing the upper bound on the prior to the same value (up to sampling error). Note, since the -1PN EsGB correction is manifestly negative across the entire parameter space, only negative samples of $\delta\psi_{-2}$ can be used.

\begin{figure}[h]
    \centering
    \includegraphics[width=\columnwidth]{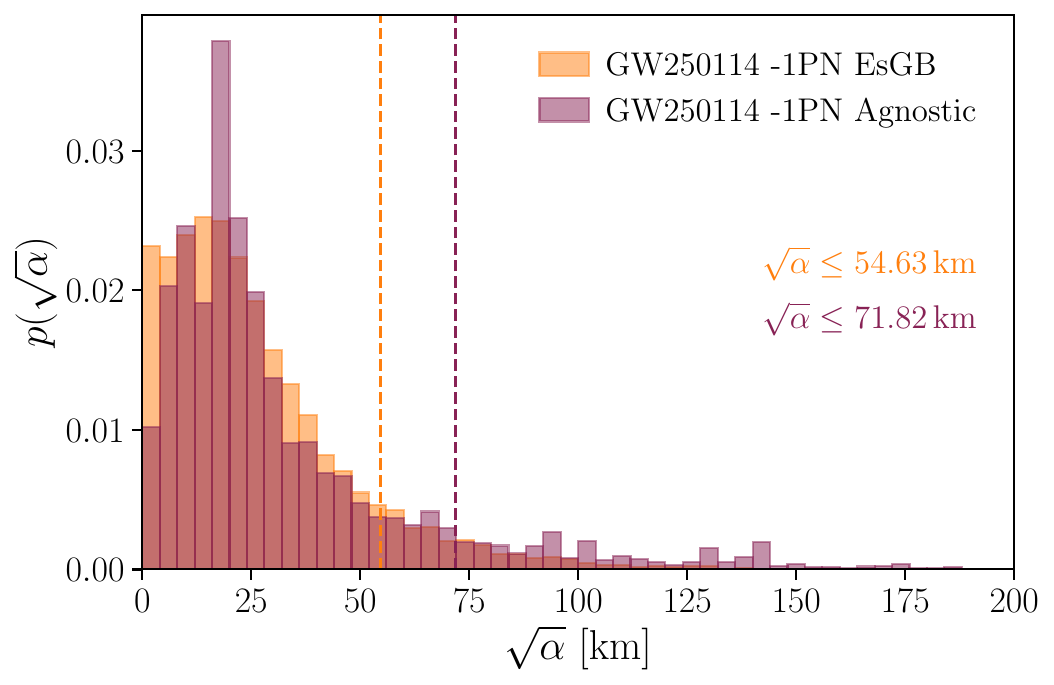}
    \caption{Comparison of the posterior distribution on $\sa$ from directly sampling over $\sa$ (i.e. implementing Eq.~\ref{eq:functional_form_of_deviations} in our waveform) at -1PN, against that obtained from performing an agnostic analysis and mapping samples over to $\sa$. The transformation from $\delta\psi_{-2} \rightarrow \sa$ leads to a non-smooth distribution $p(\sa)$, with lower support for $\sa = 0$ than that obtained from directly sampling over $\sa$.}
    \label{fig:EsGB_dchi_m1pn_alpha_gb_sqrt_comparison}
\end{figure}

The resulting distribution is shown in Fig.~\ref{fig:EsGB_dchi_m1pn_alpha_gb_sqrt_comparison}. There is a noticable difference between the 90\% C.I. on the $\delta \psi_{-2} \rightarrow \sa$ distribution and that obtained by sampling directly over $\sa$, a feature which is not observed with an event like GW230529 \cite{Sanger:2024axs}. The fact that $p(\sa)$ as obtained from the dipole term is very broad (in stark contrast to the highly constrained agnostic term) can be understood as follows: For GW250114 the mass weighted spin difference, $S = (m_1^2s_2 - m_2^2s_1)^2$, is small, since the mass and spins of the progenitors are approximately the same, with the factor of $M^{-4}$ also contributing a small amount since the total mass is large. Therefore, small values of $\delta \psi_{-2}$ map to large values of $\sa$. The converse is true for systems like GW230529; the mass weighted spin difference is large since the spin term vanishes for a neutron star, and the denominator is small since the total mass and mass ratio are both small quantities. Therefore, small values of $\delta \psi_{-2}$ map to small values of $\sa$, leading to tight constraints. 
Despite the high SNR of GW250114, the roughly equal mass, non-spinning composition of the binary means that dipole radiation is suppressed and so the dipole term does not constrain the theory. However, higher PN orders have additional terms that do not depend on the mass-weighted spin parameter and are able to constrain $\sa$ by an additional order of magnitude \footnote{This does not include the 0.5PN term, which like the dipole term, is also proportional to $S$.} (see Tab.~\ref{tab:pn_order_constraints})

\subsection{Validity of Single PN Order Constraints}

In Tab.~\ref{tab:pn_order_constraints}, we show the 90\% upper bound on $\sa$ for GW250114, at each PN order in the theory-specific and agnostic approaches, with the corresponding $\zeta$ values. We find that for both cases, $\zeta$ exceeds the weak-coupling limit at -1PN, 0.5PN and 1PN order. Therefore, we cannot assign any physical meaning to the bounds obtained at these orders. Note, however, in the full analysis whereby we consistently vary all available PN orders as described in Sec.~\ref{sec:corrections_to_waveform_phase} (see Fig.~\ref{fig:250114_v_pop}), we find that $\zeta \approx 0.06$, which obeys the weak-coupling restriction and resolves this problem.
Additionally, we show the results from analysis of GW$231226\_101520$ and GW$230627\_015337$ (hereafter referred to as GW$231226$ and GW$230627$, respectively) \cite{LIGOScientific:2025slb}, binary black hole systems with disparate chirp masses, $\mathcal{M}$, but similar SNRs. In Tab.~\ref{tab:pn_order_constraints}, we show that GW$230627$ gives much tighter constraints over GW$231226$, due to the significantly lower chirp mass of the system. Furthermore, the EsGB analysis at -1PN gives constraints that obey the weak-coupling condition for GW$230627$, but not for GW$231226$. Hence, while increased SNR leads to tighter constraints on agnostic parameters, the nature of the binary is the primary factor in determining valid constraints in EsGB, with SNR playing a secondary role.

\begin{table}[ht]
    \small
    \centering
    \caption{The 90\% upper bounds on $\sa$ from the theory-specific EsGB and agnostic analyses for each PN order. We additionally show the weak-coupling parameter, $\zeta$. In boldface are the values of $\zeta$ which exceed the weak-coupling limit. For each event, we show the chirp mass, $\mathcal{M}$, effective (dimensionless) spin, $\chi_\mathrm{eff}$, and the matched-filter network SNR, $\rho_\mathrm{N}^\mathrm{mf}$. We use uniform priors for all runs, with the EsGB and agnostic runs taking the ranges $\pi(\sa) \sim \mathcal{U}(0,200) \; \mathrm{km}$ and $\pi(\delta\psi_n) \sim \mathcal{U}(-5,5)$, respectively. Note, as explained in the main text, the resulting transformed posteriors on $\sa$ in the agnostic case are truncated at $\sa = 200 \; \mathrm{km}$ such that the two posterior distributions have consistent priors.}
    \label{tab:pn_order_constraints}
    \setlength{\tabcolsep}{0.0cm}
    \renewcommand{\arraystretch}{1}

    \newcommand{\rowtop}{\rule{0pt}{2.8ex}}
    \newcommand{\rowbot}{\rule[-1.2ex]{0pt}{0pt}}

    \rowcolors{2}{white}{lightblue}

    \begin{tabular}{
    @{}
    >{\minipage[c]{0.22\columnwidth}\raggedright\arraybackslash\rowtop}
    l
    <{\unskip\rowbot\endminipage}
    >{\minipage[c]{0.24\columnwidth}\centering\arraybackslash\rowtop}
    l
    <{\unskip\rowbot\endminipage}
    >{\minipage[c]{0.15\columnwidth}\centering\arraybackslash\rowtop}
    l
    <{\unskip\rowbot\endminipage}
    >{\minipage[c]{0.24\columnwidth}\centering\arraybackslash\rowtop}
    l
    <{\unskip\rowbot\endminipage}
    >{\minipage[c]{0.15\columnwidth}\centering\arraybackslash\rowtop}
    l
    <{\unskip\rowbot\endminipage}
    @{}
    }
        \hline\hline

        \rowcolor{white}
        \textbf{PN Order} &
        \multicolumn{2}{c}{\rowtop\textbf{EsGB}\rowbot} &
        \multicolumn{2}{c}{\rowtop\textbf{Agnostic}\rowbot} \\
        \cline{2-5}\noalign{\vskip\arrayrulewidth}

        \rowcolor{white}
        \rule[-0.9ex]{0pt}{2.5ex} &
        $\sa$ [km] &
        $\zeta$ &
        $\sa$ [km] &
        $\zeta$ \\
        \hline\hline

        \rowcolor{white}
        \multicolumn{5}{@{}l@{}}{\global\rownum=1\relax\rowtop\textbf{GW250114}: $\mathcal{M} = 30.87 \; M_\odot$, $\chi_\mathrm{eff} = -0.05$, $\rho_\mathrm{N}^\mathrm{mf} = 76.22$\rowbot} \\
        \hline

        $-1$PN  & 54.63 & $\mathbf{82.062}$ & 71.82  & $\mathbf{249.295}$ \\
        $0$PN   & 7.35  & 0.030 & 7.57   & 0.034 \\
        $0.5$PN & 56.87 & $\mathbf{93.337}$ & 75.67  & $\mathbf{282.503}$ \\
        $1$PN   & 15.42 & $\mathbf{0.575}$  & 15.32  & $\mathbf{0.564}$ \\
        $1.5$PN & 7.46  & 0.030 & 7.41   & 0.029 \\
        $2$PN   & 8.17  & 0.043 & 7.91   & 0.038 \\
        All PN  & 8.85  & 0.062 & -- & -- \\
        \hline\hline

        \rowcolor{white}
        \multicolumn{5}{@{}l@{}}{\global\rownum=1\relax\rowtop\textbf{GW231226}: $\mathcal{M}=40.18 \; M_\odot$, $\chi_\mathrm{eff} = -0.06$, $\rho_\mathrm{N}^\mathrm{mf} = 34.01$\rowbot} \\
        \hline

        $-1$PN  & 45.68 & $\mathbf{28.652}$ & 54.63 & $\mathbf{58.274}$ \\
        $0$PN   & 10.57 & 0.139 & 10.21 & 0.111 \\
        $0.5$PN & 47.87 & $\mathbf{31.553}$ & 44.01 & $\mathbf{22.760}$ \\
        $1$PN   & 20.18 & $\mathbf{1.661}$  & 20.48 & $\mathbf{1.802}$ \\
        $1.5$PN & 10.91 & 0.109 & 11.32 & 0.126 \\
        $2$PN   & 12.24 & 0.179 & 12.40 & 0.187 \\
        All PN  & 14.85 & 0.438 & -- & -- \\
        \hline\hline

        \rowcolor{white}
        \multicolumn{5}{@{}l@{}}{\global\rownum=1\relax\rowtop\textbf{GW230627}: $\mathcal{M} = 6.41 \; M_\odot$, $\chi_\mathrm{eff} = 0.00$, $\rho_\mathrm{N}^\mathrm{mf} = 29.81$\rowbot} \\
        \hline

        $-1$PN  & 2.24 & 0.137 & 4.43 & $\mathbf{1.975}$ \\
        $0$PN   & 1.44 & 0.038 & 1.90 & 0.133 \\
        $0.5$PN & 3.75 & $\mathbf{1.063}$  & 8.04 & $\mathbf{22.918}$ \\
        $1$PN   & 3.12 & $\mathbf{0.685}$  & 3.30 & $\mathbf{0.902}$ \\
        $1.5$PN & 1.60 & 0.057 & 1.62 & 0.063 \\
        $2$PN   & 2.02 & 0.169 & 2.09 & 0.195 \\
        All PN  & 1.12 & 0.011 & -- & -- \\
        \hline\hline
    \end{tabular}
\end{table}

\subsection{Analysis of Hierarchical and GW250114 Constraints}

As established in the previous section, only the 0PN, 1.5PN and 2PN results give physically meaningful constraints in EsGB (also see Tab.~\ref{tab:pn_order_constraints}). Therefore, in the comparison between our hiererchical constraints and GW250114, we shall only consider these PN orders.

\begin{figure}[ht]
    \centering
    \includegraphics[width=\columnwidth]{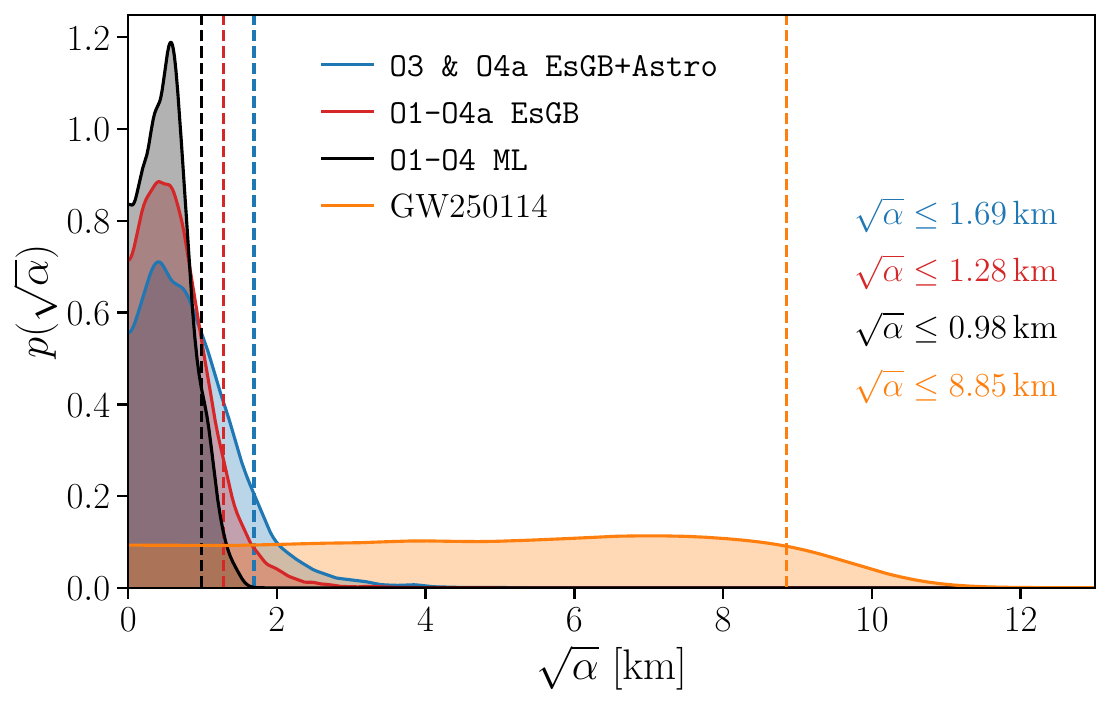}
    \caption{Distributions on $\sa$ from the \texttt{O3 \& O4a EsGB}, \texttt{O1-O4a EsGB} and \texttt{O1-O4a ML} analyses against the posterior distribution from anaylsis of GW250114, using corrections up to 2PN (see Sec.~\ref{sec:corrections_to_waveform_phase}.) Note, \texttt{O3 \& O4a EsGB} and \texttt{O1-O4a EsGB} offer posterior predictive distributions on $\sa$, and so incorporate the uncertainty from the model hyperparameters.}
    \label{fig:250114_v_pop}
\end{figure}

In Fig.~\ref{fig:250114_v_pop}, we compare the constraints obtained from GW250114 using the framework outlined in Sec.~\ref{sec:corrections_to_waveform_phase} to the population-informed constraints from the our main $\texttt{O3 \& O4a EsGB+Astro}$ analysis. We find a converse statement to that made at the start of this section: the constraints on $\sa$ from GW250114 are much less stringent than those obtained from a hierarchical analysis. This suggests that caution must be taken when drawing qualitative conclusions from agnostic constraints. We note that unlike the GWTC-4.0 hierarchical results of~\cite{LIGOScientific:2025wao}, $\texttt{O3 \& O4a EsGB+Astro}$ includes selection effects and therefore excludes O1-O2 events. For this reason, we also compare these results to those of from $\texttt{O1-O4a EsGB}$ and $\texttt{O1-O4a ML}$ for consistency, finding the same conclusions.

To validate our posterior on $\sa$ from GW250114, we perform a dedicated GR injection using IMRPhenomXPHM into Gaussian noise, with the injected parameters corresponding to the \textit{maximum a-posteriori} values from the GW250114 GWOSC data product. The posterior recovered is consistent with that found in Fig.~\ref{fig:250114_v_pop}.

\section{Conclusions}

We have performed a set of population analyses on selected events from GWTC-4.0, to test various aspects of EsGB and constrain the coupling constant, $\sa$. The main ingredient of such analyses is a series of posterior samples from each event in the chosen population. 
Single event analyses were undertaken using EsGB-specific corrections to the frequency domain phase in IMRPhenomXPHM, allowing us to obtain posterior samples on the source parameters and $\sa$. 
From these, we derived one-sided 90\% upper bounds on $\sa$ and $\zeta$ for each event, and identified a subset of eight events whose bounds on $\zeta$ violate the weak-coupling condition.
To assess how various assumptions that enter hierarchical and theory-specific tests of GR affect the constraints, we compared four likelihood constructions that differ in their treatment of the astrophysical population, selection effects, and the universality of the coupling.
In two of these, we infer the population distribution of $\sa$ hierarchically, either jointly with the astrophysical population and selection effects~\cite{Payne:2023kwj} or neglecting both~\cite{Isi:2019asy}.
The last two \textit{a priori} assume a universal coupling constant. 
One of these keeps the astrophysical modeling and replaces the population model with $\delta(\sa-\mu_\alpha)$, the other directly multiplies the single-event likelihoods following~\cite{Zimmerman:2019wzo}. 

Given the limitations of each approach, each set of results complement one another in different ways. The inclusion of selection effects when performing astrophysical modeling restricts us to events that obey specific selection criteria. Therefore, not only does the astrophysically agnostic case allow us to test the impact of astrophysical modeling, but it also gives us flexibility in the event selection due to the absence of selection effects. 
We find that joint astrophysical and EsGB modeling leads to broader distributions on the EsGB hyperparameters than the EsGB-only analysis. Whilst neglecting astrophysical modeling and selection effects does not seem to bias our results away from GR, it does tighten the bound on $\sa$ from $1.69\,\mathrm{km}$ to $1.30\,\mathrm{km}$ for the O3 and O4a events, as could be expected given the stronger modelling assumptions. 
Further analyses in the astrophysically agnostic case, including O1-O2 events and excluding events outside the weak coupling regime, show a minor impact on the resulting distributions. 
While we cannot draw any concrete conclusions on the astrophysically informed case given these results, due to how this changes the inferred astrophysical distributions, we believe that event selection should a similar impact. 
Additionally, when directly multiplying likelihoods, we explicitly assume that the EsGB coupling is universal, providing a consistency check on the hierarchical analyses which relax this assumption. 
We find no evidence for a non-universal coupling. 
The distributions on $\sa$ obtained with and without this assumption are broadly consistent, up to overall modeling systematics.
The case of joint astrophysical and EsGB modeling \textit{with} the common-coupling assumption demonstrates a similar outcome, despite the Monte Carlo issues associated to the effective sample size for our model on $\sa$. 

Complementing existing bounds on EsGB from compact binary mergers, we derive bounds on $\sa$ for all population analyses performed in this work. We find that the various constraints obtained are consistent with recent values in the literature, and are robust to astrophysical and beyond GR modeling choices, as well as event selection. In particular, the bounds obtained when using mass and spin models with less structure than the default models of GWTC-4.0 change by $\simeq 0.17 \; \mathrm{km}$, while those obtained from changing the EsGB model increase by $\simeq 0.37 \; \mathrm{km}$. Additionally, this alternative EsGB model includes additional structure in the distribution on $\sa$, for example coming from coupling functions that allow for various scalarization mechanisms. We see no evidence for this additional structure in the data, with the only difference compared to the distribution inferred by original model being an extended tail. We stress that the interpretation of our bounds on $\sa$ depends on the distribution from which they are calculated. With such results to hand, we compare our bounds on $\sa$ from the population analyses to GW250114. Importantly, we note that upon mapping agnostic constraints on GW250114 to EsGB, multiple 90\% upper bounds are outside the weak-coupling regime. Those that remain within this regime are much larger than the corresponding bounds from our population analyses, in contrast to the purely agnostic comparison between GW250114 and GWTC-4.0. Similarly, we find this statement holds when obtaining EsGB-specific constraints on GW250114 using all PN orders up to 2PN. Therefore, we emphasize that caution must be taken when interpreting agnostic results in the context of specific theories beyond GR.

As a final remark, we note that our results are subject to errors from waveform systematics and beyond GR testing frameworks. Due to the computational cost, such an exploration was beyond the scope of this work (for previous studies, see e.g.~\cite{Perkins:2021mhb}). However, it would be important to understand how these uncertainties propagate into the final population results.

\begin{acknowledgments}

The authors thank Christian Chapman-Bird for enlightening discussions. 
G.P. is very grateful for support from a Royal Society University Research Fellowship URF{\textbackslash}R1{\textbackslash}221500 and RF{\textbackslash}ERE{\textbackslash}221015. 
S.S. is grateful for support on the Royal Society University Research Fellowship URF{\textbackslash}R1{\textbackslash}221500 and RF{\textbackslash}ERE{\textbackslash}221015.
G.P. acknowledges support from STFC grant ST/Y00423X/1 and a UK Space Agency grant ST/Y004922/1.
All data in this work was obtained using the University of Birmingham’s BlueBEAR HPC, which provides a High Performance Computing service to the University’s research community, and the Bondi HPC cluster at the Birmingham Institute for Gravitational Wave Astronomy. S.S is grateful for hospitality at the ``New Frontiers in Strong Gravity'' in Benasque during the latter stages of this work. 
This material is based upon work supported by NSF’s LIGO Laboratory, which is a major facility fully funded by the NSF. The authors are grateful for computational resources provided by the LIGO Laboratory and supported by NSF Grants PHY-0757058 and PHY-0823459. 
\end{acknowledgments}

\section*{AI Statement}

The authors acknowledge Anthropic (Claude Code - Opus 5.5) and OpenAI (Astra 6) for assistance in the creation of plots and figures, fixing grammar, as well as pointing out subtle statistical features of the analyses. Any input provided by generative AI has been checked by the authors, who take sole responsibility for all results in this work.

\clearpage

\appendix

\onecolumngrid

\section{Astrophysical Distribution Parameters}
\label{appendix:astro_dist_params}

\begin{figure*}[h]
    \centering
    \includegraphics[width=\textwidth]{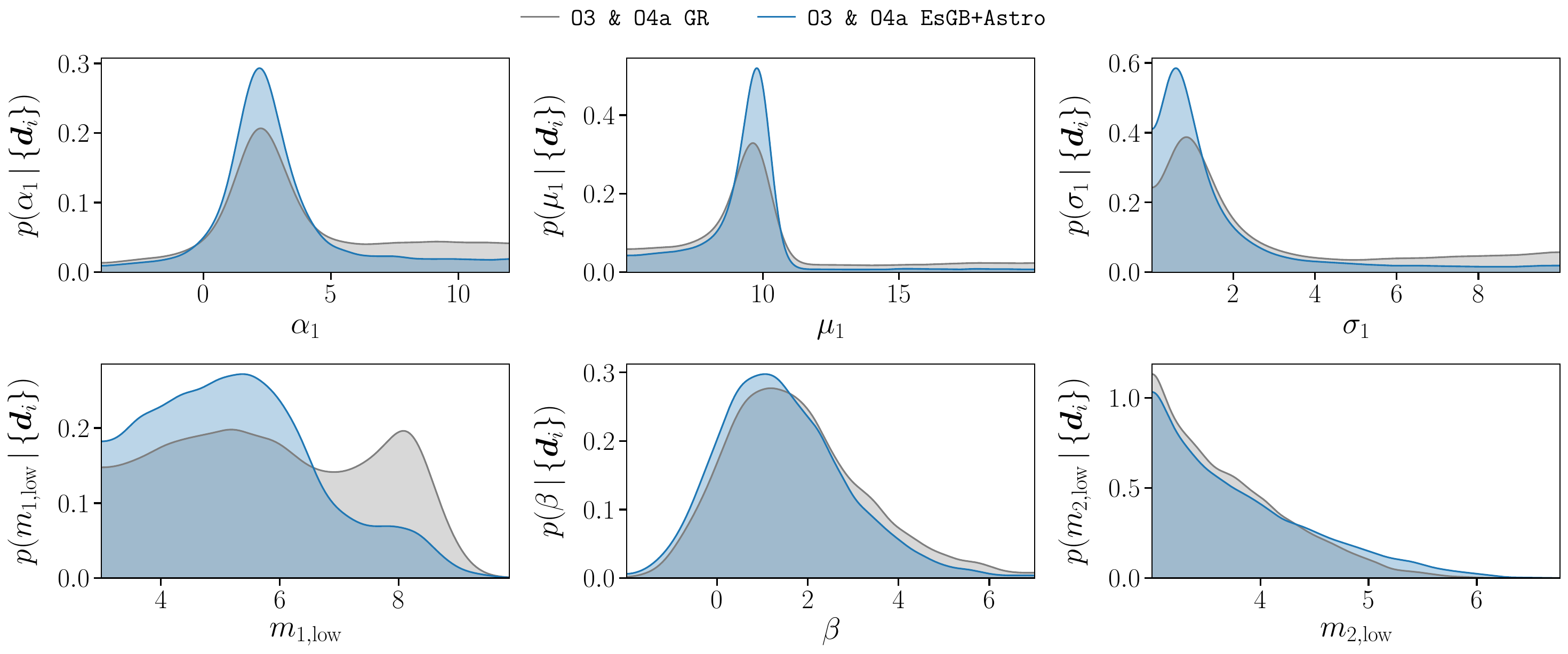}
    \caption{1D marginal distributions for the subset of hyperparameters from the $\texttt{Broken Power Law + 2 Peaks}$ mass model, shown for the \texttt{O3 \& O4a EsGB} and \texttt{O3 \& O4a GR} analyses. All other parameters from $\texttt{Broken Power Law + 2 Peaks}$ primarily govern the high-mass end of the spectrum and are therefore largely unconstrained as a result of our selection criteria.}
    \label{fig:esgb_gwtc_astro_compare_mass}
\end{figure*}

\begin{figure*}[h]
    \centering
    \includegraphics[width=\textwidth]{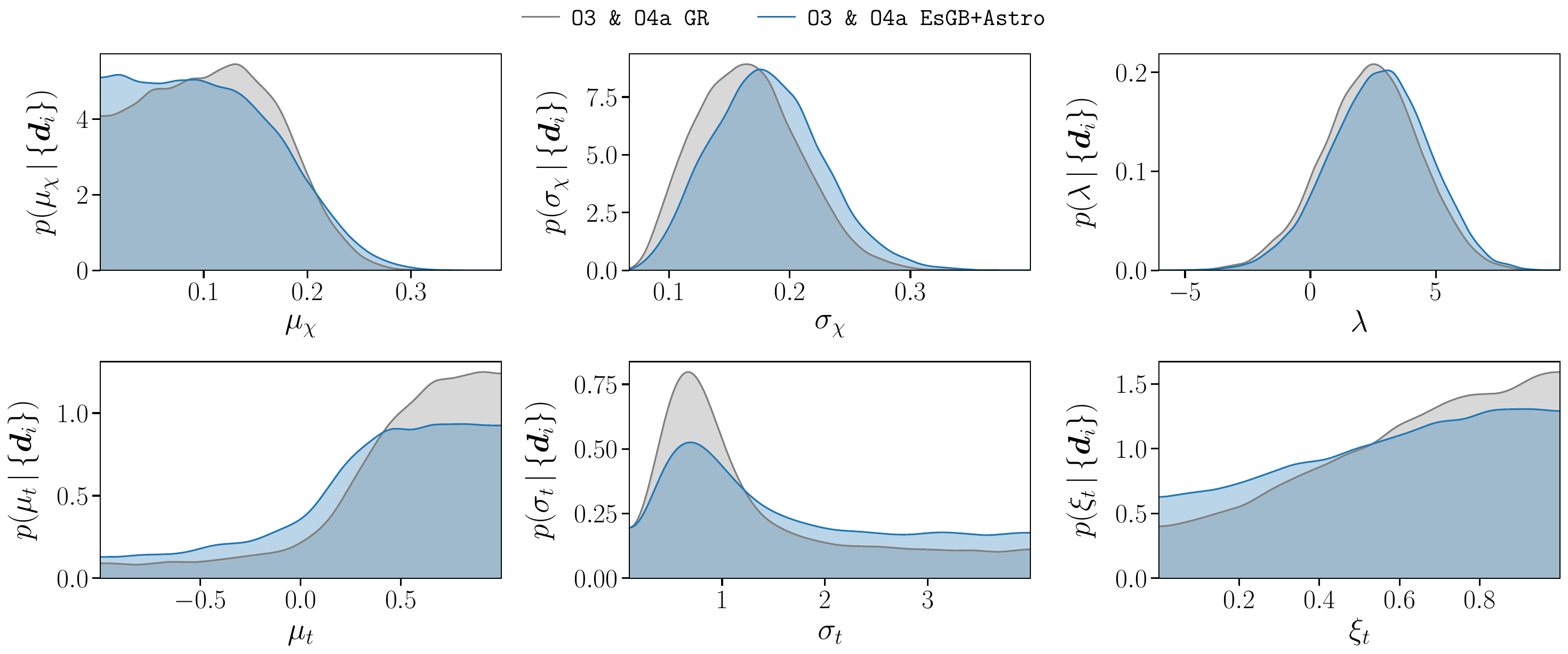}
    \caption{1D marginal distributions for the $\texttt{Gaussian Component Spins}$ and $\texttt{Power Law Redshift}$ for the \texttt{O3 \& O4a EsGB} and \texttt{O3 \& O4a GR} analyses.}
\label{fig:esgb_gwtc_astro_compare_spin_redshift}
\end{figure*}

In Fig.~\ref{fig:esgb_gwtc_astro_compare_mass}, we compare a subset of distribution parameters from the $\texttt{Broken Power Law + 2 Peaks}$ mass model. In particular, we show the parameters that govern the low mass end of the spectrum, since our selection criteria favors low mass BBH systems; the remaining parameters are largely unconstrained as we cannot inform much structure in the high-mass end of the spectrum. Additionally, we compare the posterior samples for the $\texttt{Gaussian Component Spins}$ and $\texttt{Power Law Redshift}$ models in Fig.~\ref{fig:esgb_gwtc_astro_compare_spin_redshift}. Due to the mass and spin dependence of the EsGB PN corrections discussed in Sec.~\ref{sec:corrections_to_waveform_phase}, the inference of a non-zero $\sa$ at the individual event level induces changes in the posteriors of the masses, spins and redshift with respect to the GR hypothesis. At the hierarchical level, this naturally manifests as small differences in the hyperparameters which can be seen in Figs.~\ref{fig:esgb_gwtc_astro_compare_mass} \&~\ref{fig:esgb_gwtc_astro_compare_spin_redshift}.


\begin{figure*}[h]
    \centering
    \includegraphics[width=\textwidth]{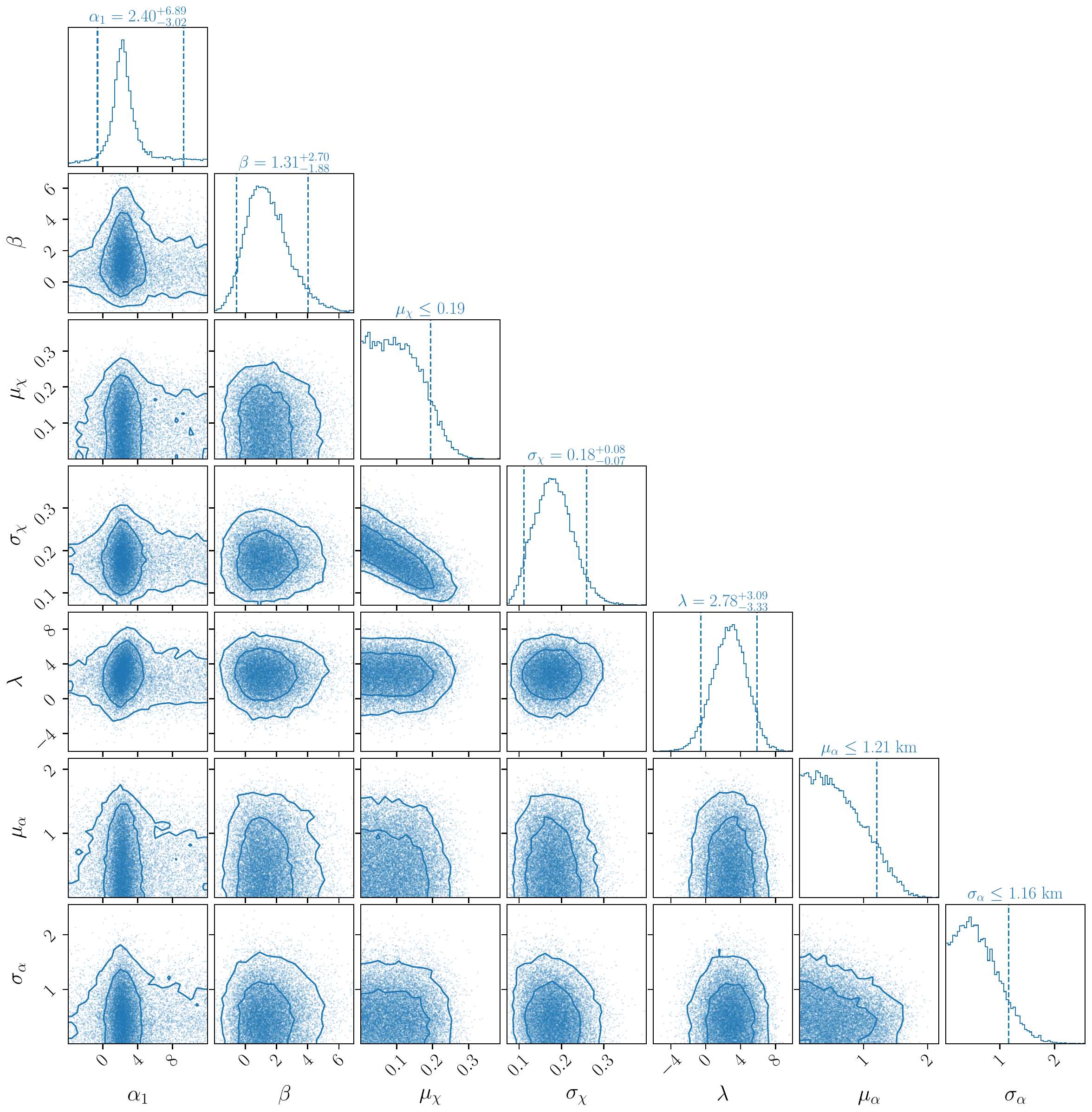}
    \caption{1D and 2D marginal distributions for the \texttt{O3 \& O4a EsGB+Astro} analysis for a a subset of the hyperparameters from the full set of population models. The 2D marginals do not show any obvious correlation between the EsGB hyperparameters and those of the mass, spin and redshift models. For $\mu_\chi$, $\mu_\alpha$ and $\sigma_\alpha$, we quote a one-sided 90\% upper bound, while for the other parameters we quote the median value with an equal-tailed 90\% credible interval.}
    \label{fig:esgb_corner_plot_astro}
\end{figure*}

In Fig.~\ref{fig:esgb_corner_plot_astro}, we show the 1D/2D marginal posterior distributions for selected astrophysical distribution parameters and the EsGB parameters, $\mu_\alpha$ and $\sigma_\alpha$, where we find no clear evidence of correlations between the EsGB and astrophysical parameters.

\section{Gaussian Kernel Smoothing of Posterior Samples}
\label{app:gaussian_kernel_smoothing_of_posterior_samples}

\begin{figure*}[h]
    \centering
    \includegraphics[width=\textwidth]{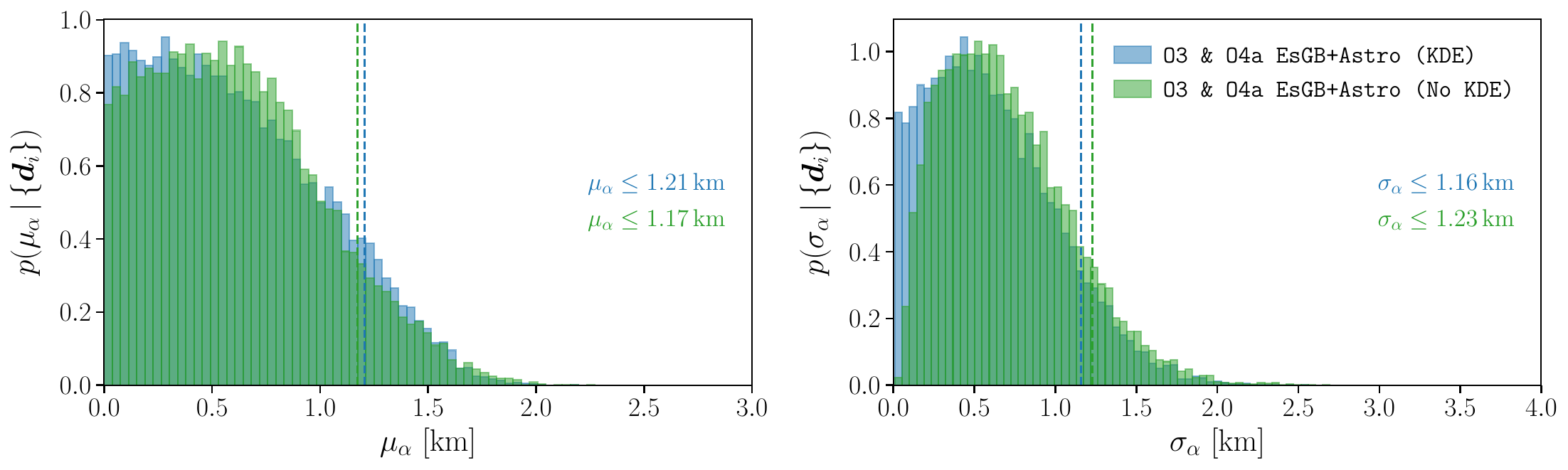}
    \caption{Posteriors on the \texttt{Truncated Gaussian} hyperparameters when smoothing the $\sa$ samples with Gaussian kernels (Blue) and when using the raw samples (Green). Notably, without smoothing the posterior on $\sigma_\alpha$ has little support as $\sigma_{\rightarrow 0}$, spuriously disfavouring the GR limit of $(\mu_{\alpha},\sigma_{\alpha}) = (0,0).$}
    \label{fig:esgb_kde_vs_no_kde}
\end{figure*}

Here, we explicitly demonstrate the Monte Carlo convergence issues outlined in Sec.~\ref{sec:population_models} for the \texttt{Truncated Gaussian} model. On the right hand panel of Fig.~\ref{fig:esgb_kde_vs_no_kde}, we show the 1D marginal of $\sigma_\alpha$ from the \texttt{O3 \& O4a EsGB+Astro} analysis when calculating the hyperlikelihood using the raw $\sa$ samples. In this case, the Monte Carlo integration for the $\sigma_\alpha \rightarrow 0$ samples demonstrates poor convergence, and we see that support in this limit drops off significantly. As a result, $\mu_\alpha$ overcompensates to fit the data, giving an artificially tight posterior. To improve convergence, we follow \cite{Payne:2023kwj} and smooth the $\sa$ posterior of a single GW event with Gaussian kernel density estimation. In particular, we estimate the posterior distribution on $\boldsymbol{\theta}_i = (x_i, \boldsymbol{\vartheta}_i)$, where $x_i = \sai$, for the $i^\mathrm{th}$ event as
\begin{equation}
    p(x_i, \boldsymbol{\vartheta}_i|\boldsymbol{\boldsymbol{d}_i}) =
    \begin{cases}
        \dfrac{1}{N_s^i} \displaystyle\sum_{j=1}^{N_s^i} \delta(\boldsymbol{\vartheta}_i - \boldsymbol{\vartheta}_i^j)\Bigg[\mathcal{N}\bigg(\frac{
        x_i-x_i^j}{\sigma_{b,i}}\bigg) + \mathcal{N}\bigg(\frac{x_i+x_i^j}{\sigma_{b,i}}\bigg)\Bigg], & x_i \geq 0, \\[2ex]
        0, & x_i < 0,
    \end{cases}
\end{equation}
where $x_i^j$ is $j^\mathrm{th}$ sample of $x_i$, and $\sigma_{b,i}$ is the bandwidth of the Gaussian kernel as calculated by Scott's rule~\cite{Scott1979}. 
The Monte Carlo integration of Eq.~\ref{eq:monte_carlo_likelihood} therefore becomes

\begin{align}
    \int \mathrm{d}\boldsymbol{\theta}_i \mathcal{L}(\boldsymbol{d}_i\vert \boldsymbol{\theta}_i)\pi(\boldsymbol{\theta}_i\vert\boldsymbol{\Lambda}) & \approx \frac{1}{N_s^i} \sum_{j=1}^{N_s^i} \mathcal{Z}(\boldsymbol{d}_i) \frac{\pi(\boldsymbol{\vartheta}_i^j \vert \boldsymbol{\Lambda}_\mathrm{astro})}{\pi(\boldsymbol{\vartheta}_i^j)} \int_0^\infty \mathrm{d}x_i \, \frac{\pi(x_i| \boldsymbol{\Lambda}_\mathrm{EsGB})}{\pi(x_i)} \Bigg[\mathcal{N}\bigg(\frac{
    x_i-x_i^j}{\sigma_{b,i}}\bigg) + \mathcal{N}\bigg(\frac{x_i+x_i^j}{\sigma_{b,i}}\bigg)\Bigg] \\
    & \propto \frac{1}{N_s^i} \sum_{j=1}^{N_s^i}  \frac{\pi(\boldsymbol{\vartheta}_i^j \vert \boldsymbol{\Lambda}_\mathrm{astro})}{\pi(\boldsymbol{\vartheta}_i^j)} \frac{1}{\varsigma_i \, \Phi(\mu_\alpha/\sigma_\alpha)} \nonumber \\
    & \qquad \times \Bigg[ \mathcal{N}\bigg(\frac{x_i^j - \mu_\alpha}{\varsigma_i} \bigg) \Phi \left( \frac{\bar{\mu}_{\alpha, ij}^+}{\bar{\sigma}_i} \right) + \mathcal{N}\bigg(\frac{x_i^j + \mu_\alpha}{\varsigma_i} \bigg) \Phi \left( \frac{\bar{\mu}_{\alpha, ij}^-}{\bar{\sigma}_i} \right)\Bigg]
    \label{eq:kde_closed_form}
\end{align}
where we have used $\pi(x_i, \boldsymbol{\vartheta}_i|\boldsymbol{\Lambda}) = \pi(x_i| \boldsymbol{\Lambda}_\mathrm{EsGB})\pi(\boldsymbol{\vartheta}_i|\boldsymbol{\Lambda}_\mathrm{astro})$, $\pi(x_i, \boldsymbol{\vartheta}_i) = \pi(x_i)\pi(\boldsymbol{\vartheta}_i)$, introduced the variables
\begin{equation}
    \varsigma_i = \sqrt{\sigma_\alpha^2 + \sigma_{b,i}^2} \;\;\;, \;\;\; \bar{\sigma}_i = \sqrt{\frac{\sigma_\alpha^2\sigma_{b,i}^2}{\sigma_\alpha^2 + \sigma_{b,i}^2}} \;\;\;, \;\;\; \bar{\mu}_{\alpha, ij}^\pm = \frac{\mu_\alpha \sigma_{b,i}^2 \pm x_i^j \sigma_\alpha^2}{\varsigma_i^2},
\end{equation}
and used the fact that our PE prior on $x_i$ is uniform. As in Sec.~\ref{sec:astrophysically_agnostic_likelihood}, we note that while the PE prior factorization is exact up to a redshift factor in the upper bound of $\pi(x_i)$, the above relation is applicable since we have vanishing posterior support near this bound. Implementing this smoothing procedure, we find improved convergence of the likelihood integration, and therefore increased support, in the $\sigma_\alpha \rightarrow 0$ limit. Consequently, the overcompensation of $\mu_\alpha$ due to the biased $\sigma_\alpha$ is corrected. Hence, KDE smoothing is necessary to avoid false claims of a deviation from GR and provide robust bounds on the theory.

In Sec.~\ref{sec:common_coupling_with_astrophysical_modeling}, we discussed the ability to obtain direct constraints on $\sa$ while keeping the astrophysical modeling, by taking the $\sigma_\alpha \rightarrow 0$ limit of the \texttt{Truncated Gaussian} model. In this model, each hyperposterior draw, $\mu_\alpha^k$, with $\sigma_\alpha = 0$ fixed, gives rise to a delta function centered on $\mu_\alpha^k$. In particular, the above Gaussian-smoothed model (Eq.~\ref{eq:kde_closed_form}) has the limits $\varsigma_i \rightarrow \sigma_{b,i}$, $\bar{\sigma}_i \rightarrow 0$ and $\bar{\mu}^\pm_{\alpha,ij} \rightarrow \mu_\alpha$ assuming $\mu_\alpha > 0$, with the cumulative distribution functions tending to unity. To make this limit numerically stable, we construct an independent model which smooths a mirrored set of delta functions with the same Gaussian kernels above. In particular, we construct the likelihood as

\begin{align}
\label{eq:common_coupling_astro}
    \mathcal{L}(\{\boldsymbol{d}_i\} \mid \sa, \boldsymbol{\Lambda}_\mathrm{astro}) \propto \prod_{i=1}^{N_\mathrm{obs}} \frac{1}{\xi(\boldsymbol{\Lambda}_\mathrm{astro})} \frac{1}{N_s^i} \sum_{j=1}^{N_s^i} \frac{\pi(\boldsymbol{\vartheta}_i^j \vert \boldsymbol{\Lambda}_\mathrm{astro})}{\pi(\boldsymbol{\vartheta}_i^j)} 
    \times \frac{1}{\sigma_{b,i}} \Bigg[ \mathcal{N}\bigg(\frac{x_i^j - \sa}{\sigma_{b,i}}\bigg)  + \mathcal{N}\bigg(\frac{x_i^j + \sa}{\sigma_{b,i}}\bigg) \Bigg],
\end{align}
where we note the bandwidth of each Gaussian is given by Scott's rule, $\sigma_{b,i}$.

\section{EsGB Post-Newtonian Waveform Corrections}
\label{app:esgb_post_newtonian_waveform_corrections}

For completeness, we augment the PN corrections of \cite{Lyu:2022gdr} with the 1.5PN correction of \cite{Sanger:2024axs}; thus, we provide the PN corrections up to 1.5PN in the non-spinning sector (with partially complete 2PN), including terms due to the spin correction of the scalar charge. 

\begin{align}
    c_{-2} & = -\frac{5 \pi}{448} \frac{(m_1^2 s_2 - m_2^2 s_1)^2}{\eta^{5} M^4} \,,\\[1ex]
    c_0 & = -\frac{5 \pi}{43008} \frac{(659+728\eta)(m_1^2 s_2 - m_2^2 s_1)^2}{\eta^{5} M^4} - \frac{5 \pi}{16} \frac{s_1 s_2}{\eta^3}\,,\\[1ex]
    c_1 & = \frac{75 \pi^2}{448} \frac{(m_1^2 s_2 - m_2^2 s_1)^2}{\eta^{5} M^4}\,,\\[1ex]
    c_2 & = -\frac{5 \pi}{48384} \frac{(m_1^2 s_2 + m_2^2 s_1)^2\,(535+924\eta)}{\eta^{5} M^4} \notag\\
    &\quad - \frac{25 \pi}{576} \frac{(m_1^2 s_2 - m_2^2 s_1)^2}{\eta^{5} M^4} \bigg[ \frac{12497995}{1016064} - \frac{11(m_1-m_2)(m_1^2 s_2 +m_2^2 s_1)}{2 M (m_1^2 s_2 - m_2^2 s_1)} + \frac{15407 \eta}{1440} + \frac{165 \eta^2}{16} \bigg]\,,\\[1ex]
    c_3 & = -\frac{6\pi^2 s_1 s_2}{\eta^3} + \frac{\pi^2}{7168\, \eta^5 M^4} \Big[ (12571 + 8148\,\eta)\,(m_1^2 s_2 - m_2^2 s_1)^2 \notag\\
    &\quad + 3584\,(21 + 2\eta)\, m_1^2 m_2^2 s_1 s_2 + 3584\, \eta^2 M^2 \,(m_1^2 s_2^2 + m_2^2 s_1^2) \Big]\,,\\[1ex]
    c_4 & = \frac{5 \pi}{32514048} \frac{1}{\eta^{5} M^5} \bigg[(m_1^5 s_2^2 + m_2^5 s_1^2)(-4341025 + 65553264 \eta - 684432 \eta^2) \notag\\
    & \quad + \eta M^2 ( m_1^3 s_2^2 + m_2^3 s_1^2) (20044511 + 65553264 \eta - 684432 \eta^2) \notag\\
    & \quad + 54 \eta^2 M^5 s_1 s_2 (12952549 - 19310256 \eta - 366128 \eta^2) \bigg]
    + \cdots.
\end{align}

Here, the ellipses denotes an unknown correction to the 2PN expression, while $n/2$ labels the PN order (which is different to the convention used in \cite{Lyu:2022gdr}).

\clearpage
\twocolumngrid
\bibliography{references.bib}

\end{document}